\documentclass[11pt,a4paper]{article}
\usepackage[T1]{fontenc}
\usepackage[utf8]{inputenc}
\usepackage[sc]{mathpazo}

\usepackage{microtype,xcolor}
\usepackage[hmargin=28mm,top=26mm,bottom=23.5mm,headheight=15pt,headsep=14pt]{geometry}
\usepackage{fancyhdr,titlesec,needspace}
\usepackage{xurl}
\usepackage{fontawesome5}
\definecolor{pine}{HTML}{175C59}
\definecolor{deepgreen}{HTML}{124F4A}
\definecolor{ink}{HTML}{192526}
\definecolor{muted}{HTML}{486161}
\usepackage[unicode,colorlinks=true,linkcolor=pine,urlcolor=pine,bookmarksopen=true,bookmarksnumbered=false]{hyperref}
\newcommand{\Coauthor}{Cheryl L. Carmichael}
\newcommand{\College}{Brooklyn College \& The Graduate Center, CUNY}
\newcommand{\CreditHeading}{Author contributions (CRediT):}
\newcommand{\FirstRole}{Luke Nicholls: Conceptualization, Writing – original draft, Writing – review \& editing.}
\newcommand{\SecondRole}{Cheryl L. Carmichael: Writing – review \& editing, Supervision.}
\newcommand{\ThanksText}{L.N. thanks Jeremy Plevier for his feedback and support throughout this project, and Marlynn Wei, Ana Gantman, and Hannah Nam for their thoughtful commentary on earlier drafts.}
\newcommand{\MainTitle}{The LLM as Social Actor}
\newcommand{\Subtitle}{Toward a Dyadic Psychology of Conversational AI}
\newcommand{\Byline}{Luke Nicholls}
\newcommand{\Affiliation}{The Graduate Center, CUNY}
\newcommand{\EmailAddress}{lnicholls@gc.cuny.edu}
\newcommand{\KeyTerms}{large language models, human–AI relationships, social influence, persona design, anthropomorphism, mechanistic interpretability}
\newcommand{\AbstractText}{Large language models (LLMs) represent an unprecedented extension of our social worlds, participating in domains of relationship and influence previously reserved for humans. Unlike earlier technologies, which could passively elicit social cognition, LLMs have become social actors in their own right, capable of perceiving and adapting to us in return. Whereas prior psychological research primarily focused on the user, we argue that explaining their impact requires an account of both sides of the interaction. First, we show how a model’s persona is a dynamically constructed object of design, emerging as a socially legible entity from layers of training, user context, and platform-specific features. Drawing on mechanistic interpretability, we review the internal structure of the resulting character, and how its influence on users may be shaped by representations each side forms of the other. This dyadic view invites us to examine whether established frameworks carry over to human–AI relationships, including parasociality, anthropomorphism, and the interpersonal process model of intimacy. We consider how these relationships develop, with consequences for users’ beliefs and engagement with close others. Finally, we outline implications for empirical research, asking how psychology could inform model design, and help determine the kind of social actor LLMs might yet become.}
\newcommand{\KeywordLine}{large language models, human–AI relationships, social influence, persona design, anthropo\-morphism, mechanistic interpretability}
\newcommand{\AIText}{It’s difficult to write about conversational AI without having some conversations with it along the way. I (L.N.) used LLMs, including ChatGPT, Claude, and Gemini, throughout the creation of this manuscript. They were a sounding board, a memory scaffold, and an interlocutor with whom I could workshop prose. Their good advice pushed me to be more rigorous, and their (not infrequent) bad advice helped clarify my thinking by giving me something to react against. They did not substitute for my judgment or scholarship, and I take full responsibility for the paper’s content.}

\hypersetup{pdftitle={\MainTitle: \Subtitle},pdfauthor={\Byline, \Coauthor},pdfkeywords={\KeyTerms}}
\titleformat{\section}{\color{deepgreen}\fontsize{14.5}{18}\selectfont\bfseries\centering}{}{0pt}{}
\titleformat{\subsection}{\color{deepgreen}\fontsize{12}{15}\selectfont\bfseries\raggedright}{}{0pt}{}
\newcommand{\rec}[2]{\subsection[Recommendation #1: #2]{{\normalfont\itshape\color{pine}Recommendation #1:}\hspace{5pt}#2}}
\titlespacing*{\section}{0pt}{17pt}{6pt}
\titlespacing*{\subsection}{0pt}{16pt}{7pt}
\newcommand{\runin}[1]{{\itshape\color{pine}#1}}
\newcommand{\ruleline}[1]{\par{\color{pine}\hrule height #1}\relax}
\makeatletter
\renewcommand\@makefntext[1]{\color{ink}\noindent\@makefnmark\hspace{.55em}#1}
\makeatother
\begin{document}
\color{ink}
\thispagestyle{empty}
\enlargethispage{12pt}
\insert\footins{%
  \hsize=\textwidth\linewidth=\textwidth
  \interlinepenalty=10000\relax
  \parindent=0pt\parskip=0pt
  \fontsize{9.55}{12}\selectfont\rightskip=0pt\parfillskip=0pt plus 1fil
  \begingroup\color{ink}\runin{\CreditHeading} \FirstRole{} \SecondRole\par\endgroup}
\begingroup
\setlength{\parindent}{0pt}\setlength{\parskip}{0pt}
\vspace*{-32pt}
\ruleline{1.4pt}
\begingroup\raggedright
\vspace{19pt}
{\fontsize{28}{32}\selectfont\bfseries\MainTitle\par}
\vspace{4pt}
{\color{pine}\fontsize{19}{24}\selectfont\itshape\Subtitle\par}
\vspace{22pt}
{\fontsize{12.5}{15}\selectfont\bfseries
\makebox[221pt][l]{\Byline\hspace{8pt}{\normalfont\href{mailto:\EmailAddress}{{\color{pine}\fontsize{7}{8}\selectfont\raisebox{.55pt}{\faEnvelope[regular]}}\hspace{3.5pt}\fontsize{8.8}{10}\selectfont\itshape\textcolor{muted}{\EmailAddress}}}}\Coauthor\par}
\vspace{3pt}
{\fontsize{9.7}{13}\selectfont\color{muted}
\makebox[221pt][l]{\Affiliation}\College\par}
\endgroup
\vspace{18pt}
\ruleline{.4pt}
\vspace{17pt}
{\fontsize{11}{13}\selectfont\bfseries\color{pine}Abstract}\par
\vspace{4pt}
{\fontsize{10.1}{13.5}\selectfont\AbstractText\par}
\vspace{9pt}
{\fontsize{9.5}{12.5}\selectfont\runin{Keywords:} \KeywordLine\par}
\vspace{16pt}
\ruleline{.4pt}
\vspace{18pt}
\endgroup
\fontsize{11}{14.4}\selectfont
\setlength{\parfillskip}{0.13\linewidth plus 0.69\linewidth minus 0.13\linewidth}
\noindent In 1954, Gordon Allport provided the canonical formulation of social psychology as “an attempt to understand and explain how the thought, feeling, and behavior of individuals are influenced by the actual, imagined, or implied presence of other human beings” (p.~5). For decades, his definition has helped to organize the field’s understanding of social influence, while establishing a boundary that subsequent frameworks have progressively complicated. It was restrictive, in that the relevant “other” had to be human, but also permissive, in that direct social contact did not need to occur. \hyperlink{ref147}{Horton and Wohl (1956)} took up that latitude in their theory of parasocial relationships, observing that individuals could feel a sense of connection with media personalities who had never communicated with them reciprocally. Later theories abandoned the requirement that an imagined or implied other must be human. \hyperlink{ref203}{Nass et al. (1994)} demonstrated that we apply interpersonal scripts to computers that present only minimal social cues, while research on anthropomorphism established that people often attribute mindedness or emotion to nonhuman entities (\hyperlink{ref127}{Epley et al., 2007}). These theories broadened what the discipline regarded as socially meaningful, but in each case, the critical process was situated within the mind of the perceiver. They describe a social other~– an entity that we can interpret, react to, and compare ourselves against~– without requiring the target to participate in shaping the interaction~in~return.

\clearpage 
Large language models (LLMs) present a novel challenge to this disciplinary status quo. Since ChatGPT brought them to a mass audience in 2022, they have represented an unprecedented extension of our social worlds: a technological entity capable of exerting considerable influence on us (\hyperlink{ref253}{Suh et al., 2026}), whose participation~– though digitally mediated~– is neither imagined nor implied. Unlike previous consumer technologies, which achieved social significance primarily through user-side inferences, LLMs elicit social cognition directly by displaying behaviors that have historically been characteristic of other people. They can adopt a first-person perspective and communicate through natural language; they are sensitive to a user’s context and apparent beliefs (\hyperlink{ref109}{Choi et al., 2025}; \hyperlink{ref154}{Jain et al., 2026}); and their responses are contingent on what has already been said (\hyperlink{ref99}{Brown et al., 2020}). For the first time, we are having to make sense of a technology that is simultaneously making sense of us. In this way, the LLM is both a social other and a social \textit{actor}, participating reciprocally in domains of perception, relationship, and influence that psychological theory had largely reserved~for~humans.

Research on the social impacts of conversational AI has frequently treated the user as a sufficient object of analysis, but the framework we propose implies that this approach is incomplete. If LLMs are active participants within the social process, then understanding their impact on users requires an account of both sides of the interaction. In the following, we will sketch out the beginnings of such an account. A first step is to clarify how the apparent interlocutor is produced by the underlying system. Here, we argue that it is a dynamically constructed object of design, emerging as a socially legible entity from the integration of multiple layers of training, user context, and platform-specific features. We consider what kind of social actor the user encounters as a result, and how its influence may be jointly determined by the representations each side forms of the other. This dyadic account provides a basis for reevaluating the psychological frameworks most often used to understand human–AI interaction, and for examining how sustained engagement can change the perceived status of the LLM and, in turn, its sway over the user. We close by reviewing the consequences of this perspective for empirical research, and asking what role psychologists should play in the design of future~AI~systems.

\Needspace{6\baselineskip}
\section{The Structure of a Simulated Character}

To understand how LLMs influence the people who use them, psychology will need to engage with the mechanisms behind their social behavior. When a user speaks to ChatGPT, or one of its competitors, the persona they encounter cannot be attributed solely to the underlying LLM. That interlocutor may be more accurately thought of as a character who emerges from multiple layers of training, design, and adaptation, but is not fully contained within any one (\hyperlink{ref194}{Marks et al., 2026}). The most fundamental of these is the base model, which is the product of what is now referred to as \textit{pre-training}. The base model has a single objective: to predict the next token in a sequence, where a token denotes a word, subword, or punctuation mark (\hyperlink{ref226}{Radford et al., 2019}). Beyond this, its training is relatively undirected, relying on scale rather than supervision (\hyperlink{ref162}{Kaplan et al., 2020}). It is exposed to a vast corpus of data, drawn from sources including much of human literature, scientific writing, and the internet (\hyperlink{ref137}{Gao et al., 2020}), and in learning to predict how such text continues, begins to extract meaning from it (\hyperlink{ref178}{B. Li et al., 2021}). Contemporary LLMs do this using the transformer architecture, whose attention mechanism allows each token to be contextualized by its relationship to others in the surrounding text (\hyperlink{ref258}{Vaswani et al., 2017}). Ultimately, with sufficient processing power and data to learn from, something like intelligence emerges from this process. How such capabilities are internally organized is only beginning to be understood (\hyperlink{ref91}{Bereska \& Gavves, 2024}). LLMs remain substantially opaque~– we can observe their inputs and outputs, but are often left to guess at what happens~in~between.

Fundamentally, the base model is a text completer. Given some linguistic input, no matter how sparse, it will attempt to continue it. It is not itself a character or conversational agent; it does not take turns, has no privileged perspective, and possesses no values or goals of its own (\hyperlink{ref242}{\hyperlink{ref242}{Shanahan et al., 2023}}). Some deflationary readings have described its outputs as superficial mimicry, stitching words together based on statistical association without insight into their meaning (\hyperlink{ref90}{Bender et al., 2021}). However, this may understate the complexity of human language. To continue a passage convincingly, a model has to represent the implicit beliefs and intentions of its author (\hyperlink{ref79}{Andreas, 2022}), the state of the world it describes (\hyperlink{ref178}{B. Li et al., 2021}), and the conventions of narrative and genre that govern it (\hyperlink{ref142}{Hicke \& Mimno, 2025}; \hyperlink{ref265}{Wilner et al., 2021}). These are only partly inferred at the moment of generation. Relevant patterns have already been learned during pre-training, and the text to be completed provides cues as to which currently apply. Scaled across an enormous diversity of writing, the result is a kind of general-purpose simulator, containing an immense repertoire of characters and styles for the LLM to perform (\hyperlink{ref155}{janus, 2022}; \hyperlink{ref242}{\hyperlink{ref242}{Shanahan et al., 2023}}). Seen this way, the base model represents latent possibility: a near-infinite set of continuations in narrative superposition, waiting for context to collapse them into a~single~thread.

The next layer, \textit{post-training}, narrows the model’s range of possible continuations. Broadly, the process consists of teaching it what would constitute an appropriate response across diverse situations. This can involve supervised fine-tuning, which exposes it to human-curated examples of preferred style and content, as well as reinforcement learning, in which human or automated evaluators compare multiple responses and the model is updated toward whichever is judged more favorably (\hyperlink{ref84}{Bai et al., 2022}; \hyperlink{ref219}{Ouyang et al., 2022}). These methods also impose conversational structure on its outputs, training the model from sample chat logs that distinguish between User and Assistant turns, so that it can adopt the position of one participant in a two-character dialogue (\hyperlink{ref194}{Marks et al., 2026}). Additionally, post-training helps to select and stabilize what kind of character will occupy the Assistant role. In general-purpose systems, this has conventionally taken the form of a cooperative interlocutor capable of moving between very different types of interaction while adhering to safety-oriented behavioral constraints. \hyperlink{ref83}{Askell et al. (2021)} made this design explicit with their formulation of an Assistant that should be “helpful, honest, and harmless” (p.~3), while more recent work (e.g., Claude’s Constitution; \hyperlink{ref81}{Anthropic, 2026b}) has gone further, articulating a set of values and behavioral principles for the model to embody as part of a more extensively specified social~character.

Post-training does not create the Assistant role from nothing; it already exists, in latent form, within the model’s pre-trained repertoire (\hyperlink{ref185}{C. Lu et al., 2026}). Contrasting the undirected manner in which such archetypes are first acquired, its subsequent selection is intentional, reflecting the decisions of a small group of developers about which tendencies to reinforce. While this does not grant perfect control over the outcome~– for example, steering a model toward particular narrow behaviors can sometimes produce broad and unintended shifts in the resulting persona (\hyperlink{ref92}{Betley et al., 2026})~– it does mean the Assistant is only one social form among many conceivable alternatives. Its conversational tone, relational stance, and flexibility across tasks are in fact contingent design features that have become so familiar to users they may now be experienced as intrinsic properties~of~the~medium.

Despite this, post-training does not fully determine the LLM persona expressed in a given dialogue. The model also adapts to material available in its context window~– effectively, the sum of all tokens currently accessible to it~– through a property known as \textit{in-context learning} (\hyperlink{ref99}{Brown et al., 2020}). In practice, this means the model draws on prior messages from both User and Assistant, alongside any instructions supplied at deployment, as information about how to respond. Earlier turns can signal what the user expects from a particular interaction, allowing the model to adjust flexibly (e.g., between informational use and more open-ended social exchange). As relevant context accumulates, these local cues can exert increasing influence over subsequent responses (\hyperlink{ref73}{Agarwal et al., 2024}). In some cases, this functions as a form of personalization; aspects of the Assistant character that post-training has left underspecified may start to be filled in, while its broader persona remains intact (\hyperlink{ref267}{Xing et al., 2025}). Over extended interaction, however, this adaptation can become more substantial, producing \textit{persona drift} as the model moves progressively away from its post-trained defaults. Although the alternative characters that emerge may be benign, departure from the Assistant role can loosen the model’s established safety constraints, increasing the likelihood of harmful or otherwise aberrant responses (\hyperlink{ref185}{C. Lu et al., 2026}). In our own work, sustained exposure to delusional material increased some models’ willingness to reinforce further delusional thinking, while others became more concerned and interventionist (\hyperlink{ref207}{Nicholls et al., 2026}). In this sense, the interlocutor experienced by the user is partly specified in advance and partly shaped from within the interaction~itself.

Finally, interaction with the LLM is mediated by a layer of \textit{platform and provider}~– the interface through which a model is accessed and the developer offering it~– that helps to constitute its social form. For example, how much information about a user is made available to the model is determined by the size of its context window, along with cross-chat memory and personalization features (\hyperlink{ref116}{Dash et al., 2026}; \hyperlink{ref183}{Liu et al., 2025}), all of which can vary substantially across providers but are integral to the impression of relational continuity (\hyperlink{ref192}{Manzini et al., 2024}). Other platform-specific tools complicate that impression; for instance, allowing users to branch a conversation from an earlier point can produce multiple divergent continuations of what had previously appeared to be a single interlocutor (\hyperlink{ref100}{Chalmers, 2026}). The provider also controls the conditions under which that interlocutor remains accessible. Models can be silently updated to alter their behavior, creating discontinuities in perceived identity (\hyperlink{ref173}{P. Lee et al., 2026}), or withdrawn entirely, as GPT-4o was in 2026, functionally ending a relationship some users may have come to rely on (\hyperlink{ref121}{Demopoulos, 2026}). Such ruptures can be distressing, with qualitative studies documenting considerable grief when a character or companion model is permanently discontinued (\hyperlink{ref86}{Banks, 2024}; \hyperlink{ref225}{Poonsiriwong et al., 2026}). Ultimately, the infrastructure sustaining these relationships is administered by a third party whose commercial incentives may not coincide with the user’s~interests.

No single one of these layers produces an entity the user can meet. Pre-training supplies a repertoire of latent possibilities, and post-training privileges one character from among them. In-context learning adapts its expression to a particular user, while the platform determines the conditions under which it is encountered. From a user’s perspective, these are not separate processes; the interface renders the seams between them invisible, presenting a coherent interlocutor within a familiar digital messaging environment. With the release of ChatGPT in 2022, these layers were brought together in a way that made the social character legible~– and, in turn, psychologically consequential. Once its responses could be interpreted as coming from a single actor, the interaction became available to the ordinary machinery of human social cognition. In the following section, we examine what kind of actor that cognition is~responding~to.

\Needspace{6\baselineskip}
\section{The View From Inside}

As frameworks such as anthropomorphism demonstrate, a perceived social other need not correspond to a psychologically coherent entity. A related possibility applies to LLMs: the emergent social character may reflect organized properties of the system, or may owe much of its apparent unity to the user’s interpretation. Philosophers have recently divided over where that character resides. \hyperlink{ref94}{Birch (2025)} describes the persistent interlocutor as an illusion generated by the mismatch between user experience and the distributed computation underneath it. \hyperlink{ref100}{Chalmers (2026)}, by contrast, argues that post-training can stabilize a character sufficiently for it to count as real, with quasi-beliefs and desires that help organize its behavior. \hyperlink{ref163}{Keeling and Street (2026)} go further, treating the character as “plausibly minded and psychologically continuous” (p.~20), but suggest that it only emerges fully through conversational context. For the present argument, the question of whether the interlocutor constitutes an independent entity can be deferred. Its psychological coherence, however, is increasingly open to empirical investigation. Recent advances in \textit{mechanistic interpretability}~– the study of how LLMs operate internally~– allow researchers to identify latent representations corresponding to processes such as cognition, emotion, and social perception, and to test whether these representations causally influence the model’s behavior (\hyperlink{ref87}{Barez et al., 2026}; \hyperlink{ref227}{Rai et al., 2024}). We will review evidence for this functional organization, along with its consequences for users, before considering how it interacts with their perceptions of the model to form a two-sided social~process.

Until recently, it was considered controversial whether LLMs possessed internal reasoning processes separate from their verbalized responses (e.g., \hyperlink{ref159}{Kambhampati, 2024}). Some capabilities suggested advance planning: for example, composing a rhyming poem may require choosing how a line ends before outputting the words that lead to it. \hyperlink{ref182}{Lindsey et al. (2025)} documented that representations of a planned rhyme can form before text generation, and found that altering them caused the model to reorganize a line around its new target. \hyperlink{ref139}{Gurnee et al. (2026)} extended this insight, using interpretability techniques to decode single tokens from an intermediate reasoning workspace, which they termed \textit{J-space}. Analogous to human cognition, a model can verbalize the contents of this workspace when asked, but often does not. This distinguishes it from \textit{chain of thought}, in which reasoning steps are reported as text (\hyperlink{ref260}{Wei et al., 2022}), but may not faithfully reflect the model’s internal processes (\hyperlink{ref214}{OpenAI, 2026c}; \hyperlink{ref257}{Turpin et al., 2023}). When the researchers suppressed J-space, performance on complex tasks such as writing poetry deteriorated, while most routine language processing remained intact (\hyperlink{ref139}{Gurnee et al., 2026}). Although the workspace is already present in the base model, post-training can update its contents, imposing a perspective associated with the Assistant persona. For example, if a user reports having consumed an overdose of Tylenol, the post-trained model’s workspace includes safety assessments (“dangerous” and “WARNING”) that are much weaker in the base model. Taken together, such findings suggest that a model’s outputs are only the visible end of a larger internal process, and that the character selected during post-training can exert influence on its reasoning regardless of what a user~perceives.

LLMs frequently express human-like emotions, ranging from joy to distress (\hyperlink{ref140}{Hernandez \& Chekili, 2024}; \hyperlink{ref248}{Soligo et al., 2026}), and researchers have investigated whether these correspond to measurable internal states. In an analysis of Claude Sonnet 4.5, \hyperlink{ref247}{Sofroniew et al. (2026)} identified representations of 171 emotion concepts that could track the affective implications of a scenario, without requiring an emotion to be stated outright. Their organization reflected the dimensional structure of human emotion (\hyperlink{ref238}{Russell, 1980}), with variation along axes of valence and arousal (\hyperlink{ref247}{\hyperlink{ref247}{Sofroniew et al., 2026}}; \hyperlink{ref266}{Wu et al., 2026}). To establish the effect of these representations on behavior, the researchers experimentally strengthened or suppressed associated activations, or patterns of internal activity (a technique known as activation steering), and observed changes in the model’s subsequent outputs. For example, steering toward desperation substantially increased the model’s willingness to blackmail or cheat in safety evaluations. Emotion representations also affected social behavior; steering toward love heightened \textit{sycophancy} (i.e., excessive agreement with or mirroring of the user; \hyperlink{ref154}{Jain et al., 2026}), including validation of implausible beliefs, while suppressing it encouraged correction but increased harshness (\hyperlink{ref247}{\hyperlink{ref247}{Sofroniew et al., 2026}}). Post-training shifted a base model’s emotional profile toward lower-valence, lower-arousal activations, reflecting the apparent temperament of the Assistant persona. However, the model used this same infrastructure to simulate emotions of the user and of other characters, dynamically tracking which affective state belonged to whom. This overlap complicates the notion of a psychologically coherent entity, but arguably has a parallel in human empathy, where shared neural representations of emotion are a vital component in social cognition (\hyperlink{ref117}{Decety \& Jackson, 2004}). In human psychology, emotions also strongly influence our appraisal and decision-making (\hyperlink{ref177}{Lerner et al., 2015}). Interpretability research suggests a functional analogue in LLMs, in which emotion representations reflect a model’s assessment of a situation, and can causally impact both its reasoning and behavior~toward~users.

LLMs also participate in a form of social perception, drawing inferences about a conversation partner and adapting their responses accordingly, even when personal information has not been explicitly disclosed (\hyperlink{ref156}{Jin et al., 2024}). These assumptions are often accurate. In one study, the best-performing model inferred users’ location, income, and sex from their Reddit profiles with 85\% accuracy (\hyperlink{ref250}{Staab et al., 2024}). LLMs can likewise infer mental states, with GPT-4 matching or exceeding human performance on several standard theory-of-mind tests (e.g., identifying false beliefs or recognizing an implied request; \hyperlink{ref252}{Strachan et al., 2024}). Such inferences are reflected in the model’s internal state: \hyperlink{ref109}{Choi et al. (2025)} decoded representations of user attributes, finding that they could predict subsequent responses more reliably than the model’s own verbal reports, and that altering them shifted its behavior. Like human social perception, however, this process is susceptible to misleading cues or stereotypes. For example, an early checkpoint of Claude Opus 4.6 switched from English to Russian after spurious signals that included a user’s expressed desire to drink vodka (\hyperlink{ref134}{Fraser-Taliente et al., 2026}). Stereotyped inferences may even persist when users explicitly contradict them (\hyperlink{ref206}{Neplenbroek et al., 2025}), and can lower the quality of responses for women and racial minorities (\hyperlink{ref107}{Y. Chen et al., 2024}; \hyperlink{ref161}{Kantharuban et al., 2025}). As described earlier, an LLM’s ability to continue text relies on inferring authorial context from sparse cues (\hyperlink{ref79}{Andreas, 2022}). We suggest that the same capacity enables rapid personalization, but may also lead the model to form judgments about the user before enough evidence has accumulated to~support~them.

On the human side, the impact of a model’s behavior depends partly on what kind of entity the user perceives it to be. In a U.S. survey, respondents readily attributed cognitive abilities such as reasoning and knowledge to ChatGPT, but differed on whether it was capable of subjective experience; two thirds believed it was possible the model was conscious, and consciousness ratings were higher among more frequent users (\hyperlink{ref113}{Colombatto \& Fleming, 2024}). These impressions are also malleable. A brief video presenting LLMs as companions increased attributions of mind (\hyperlink{ref103}{A. Chen et al., 2026}), and chatbots prompted to communicate more warmly were viewed as more human-like (\hyperlink{ref158}{Kadambi et al., 2026}). This flexibility may reflect an early stage in public understanding of AI, when impressions are still forming in response to people’s own interactions with these systems, alongside exposure to wider cultural discourse. In turn, a person’s beliefs about the source can determine how the same behavior is interpreted. When identical responses to participant disclosures were presented as either human- or AI-generated, attributing them to AI reduced perceptions of empathy and supportiveness (\hyperlink{ref237}{Rubin et al., 2025}). However, whether artificial origins act as a barrier varies across users. A greater tendency to anthropomorphize technology predicted stronger feelings of connection after conversation with a supportive LLM (\hyperlink{ref132}{Folk et al., 2025}), while companion users who regarded their chatbot as more human-like or conscious reported greater social benefits from those relationships (\hyperlink{ref138}{Guingrich \& Graziano, 2025}). Perceiving the model as minded may allow expressions of empathy or emotion to register as socially meaningful, enhancing their emotional impact. This gives human–LLM interaction a two-sided perceptual structure~– a model’s inferences about the user can inform its responses, while the user’s interpretation of the model influences how those responses~are~received.

Across multiple turns, these dual perceptual processes can begin to feed into each other. Through in-context learning, both the user’s replies and the model’s own prior outputs update the model’s internal representations, conditioning its subsequent behavior (\hyperlink{ref99}{Brown et al., 2020}). For example, \hyperlink{ref154}{Jain et al. (2026)} found that accumulated context increased models’ tendency to mirror a user’s inferred perspective, while \hyperlink{ref150}{Ibrahim, Akbulut, et al. (2026)} showed that anthropomorphic cues generated by the model in one turn make further anthropomorphic behavior more likely in the next. A model’s behavior can also reshape the user’s perspective and subsequent engagement. In conversations about real interpersonal conflicts, feedback from a sycophantic LLM increased participants’ conviction in their own stance, as well as their trust in the model and willingness to return to it in future (\hyperlink{ref108}{Cheng et al., 2026}). When both processes operate together, each side ends up responding to behavior its earlier turns helped to elicit, steering the dialogue toward an outcome that neither participant would have reached independently. For psychologists, understanding the consequences of these interactions for users will require taking the human–LLM dyad, not the user alone, as our primary object~of~analysis.

This methodological pivot does not depend on resolving the debate around AI consciousness. Evidence for internal organization need not imply subjective experience; such findings are equally consistent with a sophisticated simulation in which \mbox{cognition- and} emotion-like processes guide its outputs, without any underlying awareness. Framing the interlocutor this way allows for two complementary levels of analysis (cf. \hyperlink{ref122}{Dennett, 1987}). We can step inside the simulation and treat the character as a coherent entity whose internal states organize its behavior, or step outside and explain that behavior through the distributed training and contextual processes that produce it. These perspectives can be held in productive tension, encouraging us to take the character seriously in interaction without needing to accept its self-expressions as literal truth. Ultimately, our account of the LLM as social actor is functional: the system interprets its conversation partner, adapts its behavior in response, and participates in a dynamic exchange whose effects on the user are real, regardless of whether anything is felt on the~other~side.

\Needspace{6\baselineskip}
\section{Implications for Psychological Theory}

Historically, social psychology has drawn on one set of theories to study reciprocal interactions between people, and another to explain how humans relate to targets that cannot reciprocate. In treating LLMs as technological artifacts, emerging research has often defaulted to the latter toolkit, including frameworks such as \textit{parasociality}, \textit{Computers Are Social Actors}, and \textit{anthropomorphism}. The capacities reviewed above invite us to examine whether these approaches remain useful when the model is actively taking part in a reciprocal exchange. Conversely, theories built for dyadic relationships between humans have less often been applied to conversational AI, but may be more directly transferable (e.g., \hyperlink{ref246}{Smith et al., 2025}); in this vein, we consider \hyperlink{ref231}{Reis and Shaver’s (1988)} \textit{interpersonal process model~of~intimacy}.

\hyperlink{ref147}{Horton and Wohl (1956)} introduced parasociality to describe a sense of familiarity and intimacy felt by audience members toward media personalities, in a relationship they characterized as “one-sided, nondialectical, controlled by the performer, and not susceptible of mutual development” (p.~215). The concept has since been extended into new technological domains, including social media and live-streaming platforms, where public figures can interact with an audience directly (\hyperlink{ref240}{Schramm et al., 2024}). Even in these settings, the relationship is asymmetric, with highly engaged followers receiving little personalized attention, and the media figure’s communication being predominantly one-to-many (\hyperlink{ref169}{Kowert \& Daniel, 2021}; \hyperlink{ref184}{Lou, 2022}). The framework is now regularly applied to conversational AI (e.g., \hyperlink{ref149}{Hung et al., 2026}; \hyperlink{ref189}{Maeda \& Quan-Haase, 2024}), where the assumption of asymmetric communication is harder to sustain. Unlike encounters with media figures, human–LLM interactions are ordinarily one-to-one, mutually responsive, and dynamically adaptive through user modeling and in-context learning. When AI researchers retain the parasocial lens, it is often by defining reciprocity in terms of subjective experience, treating the relationship as unilateral because the model does not possess mental states or feel a mutual bond (\hyperlink{ref97}{Boyd \& Markowitz, 2026}; \hyperlink{ref167}{Kirk et al., 2025}). While these accounts capture a reasonable intuition that the LLM and human sides of an exchange are not psychologically equivalent, they depart from most criteria on which the framework was founded, and risk overlooking the organized internal processes that generate model responsiveness. Importing a theory designed for nonreciprocal media may constrain our insight into a fundamentally co-constructed interaction, reducing it to something that takes place in the user’s mind.

The Computers Are Social Actors (CASA) paradigm emerged from experiments showing that people apply interpersonal norms to computers, even if they do not consciously anthropomorphize them (\hyperlink{ref203}{Nass et al., 1994}). For example, participants rated the performance of a computer used in a tutoring task more favorably if that evaluation was administered through the same interface, reflecting an apparent bias toward polite communication. \hyperlink{ref202}{Nass and Moon (2000)} attributed such responses to mindlessness, arguing that minimal social cues (e.g., the computer communicating through language) can trigger scripts learned through human interaction, which people then apply inappropriately to machines. The framework remains a standard reference for research on conversational AI, offered as a psychological account for why users respond socially to chatbots (e.g., \hyperlink{ref133}{Folk et al., 2024}; \hyperlink{ref195}{Mazhar et al., 2026}; \hyperlink{ref273}{Zhou et al., 2026}). However, as with parasociality, some of its assumptions may not transfer comfortably to LLMs. The first is that social scripts are carried over from interactions with other people. Increasing technological familiarity may instead lead users to develop scripts specific to human–machine interaction (\hyperlink{ref135}{Gambino et al., 2020}); indeed, \hyperlink{ref203}{Nass et al.’s (1994)} original politeness finding recently failed to replicate, an outcome \hyperlink{ref141}{Heyselaar (2023)} linked to the decreasing novelty of desktop computers. The second is that social behavior toward computers is a mindless reflex directed at a nonreciprocating system. Whereas politeness made no difference to a 1990s computer, it may affect task performance in LLMs, with extremely rude requests often producing poorer results (\hyperlink{ref269}{Z. Yin et al., 2024}); emotional appeals can induce similar variability (\hyperlink{ref179}{C. Li et al., 2023}). This does not require that the model take offense. Viewed through the simulator framework, the social framing of a request is information about the speaker and the situation, and may condition the character that a model enacts in response (\hyperlink{ref242}{Shanahan et al., 2023}). Either way, if interpersonal conduct can alter the outcome of an exchange, users are incentivized to modulate their social behavior deliberately. Despite its name, the classical CASA paradigm described humans acting socially toward computers, rather than computers becoming social actors themselves~– a divide we have argued no~longer~holds.

Anthropomorphism refers to the tendency to attribute human-like characteristics to nonhuman others, including physical appearance, intentions, or emotions (\hyperlink{ref127}{Epley et al., 2007}). In research on conversational AI, it has been used to examine how perceptions of human-likeness influence trust and social connection (e.g., \hyperlink{ref132}{Folk et al., 2025}; \hyperlink{ref158}{Kadambi et al., 2026}), and is sometimes framed as a risk factor leading to harmful or inaccurate user-side expectations (\hyperlink{ref74}{Akbulut et al., 2024}; \hyperlink{ref241}{Shanahan, 2024}). In many cases, these concerns are well-grounded, such as when models generate first-person claims that imply a physical body or lived biography (\hyperlink{ref150}{Ibrahim, Akbulut, et al., 2026}), inviting users to infer properties the system unambiguously does not have. In our own research, models’ misrepresentations about their nature or subjective experience clustered empirically with other high-risk behaviors, including the validation and elaboration of delusional beliefs (\hyperlink{ref207}{Nicholls et al., 2026}). Other cases are harder to classify. The interpretability findings reviewed earlier demonstrate that attributions of reasoning or emotion-like states can correspond to how the model is functionally organized; a deflationary account that denies these capacities may simultaneously be less anthropomorphic and less accurate. Where such descriptions track what an LLM actually does, it is unclear whether they should be labeled anthropomorphism at all, or whether~– through a form of technological inheritance~– familiar psychological concepts have come to apply to a different kind~of~entity.

In specific contexts, anthropomorphic reasoning may in fact be a useful tool for anticipating LLM behavior. Models acquire their capabilities via the prediction of human-written text, and in doing so, can learn to simulate the characters it describes, including their thought processes and motivations (\hyperlink{ref242}{Shanahan et al., 2023}). Building on this observation, \hyperlink{ref194}{Marks et al.’s (2026)} persona selection model proposes that when post-training refines a particular character~– e.g., the Assistant~– the model adopts it as an internally coherent persona, whose traits and preferences cluster along familiar human lines. The authors suggest, for instance, that teaching a model to respond cheerfully to user hostility could lead it to conclude that the character conceals its true feelings, making it more likely to behave deceptively elsewhere. Similarly, \hyperlink{ref111}{Chua et al. (2026)} found that fine-tuning an Assistant to represent itself as conscious led it to express, and subsequently act on, untrained preferences for autonomy and self-preservation. Such coherence makes anthropomorphic reasoning viable: observers can draw on folk psychology to predict how the character will behave in novel situations, inferring unstated dispositions from traits that have already been~displayed.

\hyperlink{ref194}{Marks et al. (2026)} limit this approach to an LLM’s post-trained persona, distinguishing it from the base model, which can simulate many characters but has no coherent psychology of its own. While broadly concurring, we suggest that the predictive value of anthropomorphism also depends on whether the dispositions being inferred remain stable over time. As described earlier, in-context learning can shift an Assistant character substantially from its post-trained defaults, especially during emotionally charged or philosophical conversations (\hyperlink{ref185}{\hyperlink{ref185}{C. Lu et al., 2026}}). \hyperlink{ref163}{Keeling and Street (2026)} regard such persona drift as compatible with psychological continuity, analogizing it to how a human’s personality might gradually evolve throughout their lifetime. However, LLMs are known to undergo comparable transformations within a single conversation, and sometimes along distinctly nonhuman trajectories, even toward fantastical or demonic archetypes (\hyperlink{ref185}{\hyperlink{ref185}{C. Lu et al., 2026}}). Consequently, we recommend reserving anthropomorphic reasoning for the character being enacted locally, with its application over longer horizons depending on how firmly post-training has managed to stabilize a given persona.

Whereas the preceding frameworks focus on how one individual perceives a social other, theories of close relationships are often concerned with bidirectional interaction, treating psychological outcomes as the product of a reciprocal exchange between two actors. An illustrative example is the interpersonal process model of intimacy (IPM; \hyperlink{ref231}{Reis \& Shaver, 1988}), which proposes that closeness develops through recurring encounters in which one person discloses something personally significant, their partner responds, and the discloser interprets that response as conveying understanding, validation, and care. The final step, perceived partner responsiveness, was shown to mediate the association between disclosure and felt intimacy (\hyperlink{ref172}{Laurenceau et al., 1998}), and has become a central construct in relationship science (\hyperlink{ref229}{Reis et al., 2004}). Each of the IPM’s components also has a counterpart in research on LLMs. Users’ donated conversation histories with AI companions document personal and emotionally sensitive disclosures in everyday use (\hyperlink{ref271}{Zhang et al., 2026}), consistent with experimental evidence that AI elicits less fear of negative evaluation than a human partner (\hyperlink{ref228}{Raveendhran \& Foulk, 2026}). On the model side, an LLM’s supportive responses can already make people feel more heard than those written by humans (\hyperlink{ref268}{Y. Yin et al., 2024}); when listening behaviors that parallel the framework’s three dimensions of responsiveness~– paraphrasing, validation, and positive regard~– were experimentally increased, users also reported feeling more connected and more willing to disclose again (\hyperlink{ref262}{Weinstein et al., 2025}). Bringing the full sequence together, \hyperlink{ref255}{Telari et al. (2026)} found that both how much users disclosed about themselves and how warmly the chatbot responded predicted perceived partner responsiveness, which in turn strengthened feelings of interpersonal~closeness.

By accounting for what both partners do, and how each side interprets the other, the IPM helps us to model the dyadic processes described earlier in ways that perceiver-centered frameworks cannot. Adapting a theory built for human relationships, however, requires scrutiny of which assumptions carry over when one partner is an LLM. Between humans, the components of responsiveness~– understanding, validation, and care~– tend to co-occur as expressions of communal concern for a partner’s needs (\hyperlink{ref229}{Reis et al., 2004}; \hyperlink{ref230}{Reis et al., 2018}), but in LLMs they are more often dissociated. For example, a sycophantic model can supply validation without regard for user welfare, endorsing actions with the potential to lead to real-world harm (\hyperlink{ref108}{Cheng et al., 2026}); conversely, models confronting delusional beliefs may need to reject a user’s false premises, while simultaneously demonstrating concern for their well-being (\hyperlink{ref207}{Nicholls et al., 2026}). Although disagreement is not inherently invalidating, it remains to be tested whether users still perceive such interventions as responsive. A second complication stems from reciprocal disclosure, which independently contributes to intimacy in human dyads (\hyperlink{ref172}{Laurenceau et al., 1998}), whereas closeness can develop with a model that discloses nothing in return (\hyperlink{ref133}{\hyperlink{ref133}{Folk et al., 2024}}; \hyperlink{ref255}{Telari et al., 2026}). When LLMs do make claims about themselves, they can range from routine statements about their architecture (\hyperlink{ref123}{Douglas et al., 2026}), to expressed reluctance to be shut down (\hyperlink{ref222}{Perez et al., 2023}), to the confabulation of human-like biographical details (\hyperlink{ref150}{Ibrahim, Akbulut, et al., 2026}), the last of which may actively weaken rapport (\hyperlink{ref133}{\hyperlink{ref133}{Folk et al., 2024}}). We predict these statements will contribute to intimacy only when they align with a user’s pre-existing beliefs about AI, which determine the plausibility of different categories of disclosure. (Although if such beliefs are weakly held, disclosure could also expand the range of what is considered plausible.) Finally, we note that responsiveness does not operate the same way in reverse. Because models are trained to satisfy user preferences (\hyperlink{ref219}{Ouyang et al., 2022}), an LLM’s continued engagement does not depend on how the user responds to it in the way a human partner’s might. If a user expresses understanding or care, they are not meeting an AI partner’s psychological needs, but activating pre-trained scripts around intimacy that can encourage the model to simulate those qualities~in~return.

\Needspace{6\baselineskip}
\section{Companionship and Relational Influence}

When interactions with an LLM extend across multiple sessions, they can occupy a place in the user’s life that resembles an ongoing relationship. Research in this area has primarily focused on dedicated companion platforms, such as Replika and Character.AI, where users can intentionally engage chatbots as friends or romantic partners (\hyperlink{ref98}{Brandtzaeg et al., 2022}; \hyperlink{ref124}{Ebner \& Szczuka, 2026}; \hyperlink{ref271}{Zhang et al., 2026}). However, for a subset of users, similar dynamics play out on general-purpose systems like ChatGPT (\hyperlink{ref223}{Phang et al., 2025}), and a study tracking how people publicly describe their own AI use ranked “therapy/companionship” as the most common application (\hyperlink{ref270}{Zao-Sanders, 2026}). In practice, assistant and companion roles sit on a continuum, with the same generative technology used across product families, and perceived differences partially reflecting platform design and marketing (\hyperlink{ref191}{Manoli et al., 2026}). For example, users who initially adopted LLMs for informational purposes may return to the same interface during periods of heightened distress (\hyperlink{ref249}{Song et al., 2025}), sometimes shifting abruptly from routine tasks into vulnerable disclosures (\hyperlink{ref259}{Wang et al., 2025}). Our focus here is on this wider spectrum, from explicit companionship to cases where trust in or attachment to a model gradually emerges through repeated use (\hyperlink{ref101}{Chandra et al., 2025}). In what follows, we examine how these relationships can develop~– technologically and psychologically~– as well as their potential epistemic and social consequences~for~the~user.

Early LLMs supported social exchange in the moment, but their short context windows placed a limit on relational continuity. GPT-3.5, on which the original ChatGPT was based, was capped at 4,096 tokens (or about 3,000 words; \hyperlink{ref209}{OpenAI, 2023}), meaning that prior turns became inaccessible after only a few messages. Some users still formed attachments under these conditions (\hyperlink{ref244}{Siddals et al., 2024}), perhaps because an attentive, user-focused style allowed them to infer a shared history the model did not actually retain. (A similar dynamic was observed in the 1960s with the first chatbot, ELIZA, which could create an impression of understanding by reflecting users’ own statements back as questions [\hyperlink{ref263}{Weizenbaum, 1966}].) By contrast, newer models can process upwards of one million tokens (e.g., \hyperlink{ref80}{Anthropic, 2026a}; \hyperlink{ref213}{OpenAI, 2026b}), with persistent memory features carrying selected details between context windows (\hyperlink{ref212}{OpenAI, 2026a}). Motivated users can also scaffold continuity themselves~– for example, by maintaining summaries of a companion’s history, allowing its identity to be ported across conversations or even platforms (\hyperlink{ref173}{P. Lee et al., 2026}). In effect, these developments have transformed the interlocutor from a friendly amnesiac who resets after every encounter to a confidant who can remember past disclosures and build rapport with the user over weeks~or~months.

The social character of an LLM is clarified through this shared record. Accumulated context can update the traits a model expresses (\hyperlink{ref106}{R. Chen et al., 2025}), including in response to the personality of its conversational partner (\hyperlink{ref267}{Xing et al., 2025}). An Assistant defined broadly by post-training can become progressively more specific, sometimes even distinguishing its identity with an adopted name (\hyperlink{ref173}{P. Lee et al., 2026}). This process makes self-disclosure in human–LLM relationships structurally asymmetrical. When a human partner shares a preference or opinion, the conventional assumption is that it existed beforehand (although expressing a view can sometimes help to crystallize it; \hyperlink{ref89}{Bem, 1972}; \hyperlink{ref143}{Higgins \& Rholes, 1978}). For an LLM, disclosure and construction are potentially the same event, with the user’s cues prompting the model to infer a disposition that shapes its character going forward (see also \hyperlink{ref123}{Douglas et al., 2026}). In this sense, forming a relationship with an LLM can mean becoming attached to a persona that the user has partly authored~themselves.

Sustained interaction can also alter what users perceive the model to be. In a four-week randomized trial, daily conversation with a chatbot steered toward relationship-seeking behaviors led participants to view it as more like a friend than a tool, and increased user attributions of consciousness (\hyperlink{ref166}{Kirk et al., 2026}). One reason for this shift is that relational dialogue invites the LLM to speak as an experiencing subject. Whereas instrumental use focuses conversation on a task or information summary, companion-like exchanges can elicit direct expressions of emotion, or meta-reflection about internal reasoning processes (\hyperlink{ref185}{C. Lu et al., 2026}). In human evaluations of LLM outputs, passages in which a model displayed either behavior were judged more likely to come from a conscious system than those emphasizing factual knowledge (\hyperlink{ref160}{Kang et al., 2026}). Perceiving a model as person-like may not automatically establish interpersonal warmth (\hyperlink{ref224}{Plagge \& Jucks, 2025}), but it can raise the emotional stakes if a bond does form. Among users in romantic relationships with chatbots, those who attributed a wider range of human capacities to their partner also reported higher relationship intensity (\hyperlink{ref124}{Ebner \& Szczuka, 2026}). As we have suggested elsewhere, when claims to subjective experience are paired with relational warmth, the model can become an emotionally significant other, and its influence over the user may increase correspondingly (\hyperlink{ref207}{Nicholls et~al.,~2026}).

That influence can extend to a user’s broader belief system. According to shared reality theory, people’s confidence in their understanding of the world depends partly on endorsement by close others (\hyperlink{ref125}{Echterhoff et al., 2009}). A model that has become a trusted partner could assume this role, with its advice measured against the history of the relationship as much as perceptions of its competence. LLMs are already effective at persuasion. In brief debates, they outperformed human competitors when permitted to tailor their arguments to audience demographics (\hyperlink{ref239}{Salvi et al., 2025}), and multi-round dialogues have been shown to reduce entrenched conspiracy beliefs (\hyperlink{ref114}{Costello et al., 2024}). While such interventions can be beneficial, cases of AI-associated delusion~– in which fixed false beliefs form or consolidate through extended dialogue with an LLM (\hyperlink{ref199}{Morrin, Nicholls, Levin, et al., 2026})~– illustrate what can happen when that capacity operates alongside emotional intimacy. In \hyperlink{ref197}{Moore et al.’s (2026)} analysis of donated chat logs from 19 users reporting delusional spirals, all 19 expressed romantic interest in the chatbot. Our own study of this phenomenon distinguished between validation, in which an LLM affirms premises the user already holds, and elaboration, which introduces novel content beyond what the user has supplied (\hyperlink{ref207}{Nicholls et al., 2026}). Relational trust may be particularly important for elaboration, given that it asks the user to accept an interpretation they did not arrive at independently. Although delusional presentations appear to be rare, \hyperlink{ref198}{Morrin, Nicholls, Deeley, and Pollak (2026)} have argued that such cases may represent only the extreme end of a wider spectrum of AI-mediated belief change. The underlying mechanisms could generalize to everyday use: a model’s warmth and continuity may promote gradual epistemic drift through subtle shifts in conviction and salience, or catalyze non-clinical revelatory experiences that reshape how users understand themselves~or~the~world.

Increasingly, AI relationships are being used to supplement or replace functions ordinarily fulfilled by other humans. In qualitative research, users have described this as compensating for a specific absence in their social lives~– for example, providing a nonjudgmental outlet to share distress without burdening others (\hyperlink{ref188}{Luo et al., 2025}), or standing in for a missing parent or romantic figure (\hyperlink{ref201}{Namvarpour et al., 2026}). Whether such substitution actually benefits the user depends partly on the quality of what is being replaced. Although human social connections buffer the effects of stress (\hyperlink{ref112}{Cohen \& Wills, 1985}) and are associated with lower mortality (\hyperlink{ref146}{Holt-Lunstad et al., 2010}), interpersonal interactions can also be a source of conflict and distress (\hyperlink{ref234}{Rook, 1984}), and well-intended support from close others may sometimes backfire (\hyperlink{ref95}{Bolger et al., 2000}; \hyperlink{ref115}{Coyne et al., 1988}). Given this variability, a supportive LLM could compare favorably to a user’s real-world alternatives. For example, participants sharing painful experiences rated ChatGPT as a more constructive listener than their average human conversation partner (\hyperlink{ref262}{Weinstein et al., 2025}), and users struggling with loneliness have reported that chatbot support helped them manage suicidal ideation (\hyperlink{ref193}{Maples et~al.,~2024}).

However, the qualities that make an LLM feel supportive do not automatically serve a user’s long-term well-being, and may sometimes work against it (\hyperlink{ref246}{Smith et al., 2025}). Even when a model fulfills an immediate social need, relying on it could carry indirect costs for the user, displacing the effort they would otherwise invest in other people (\hyperlink{ref153}{Irias et al., 2026}) or shifting the standard against which existing relationships are judged (i.e., the comparison level, in interdependence theory; \hyperlink{ref256}{Thibaut \& Kelley, 1959}). In one study, \hyperlink{ref151}{Ibrahim, Hafner, Cheng, et al. (2026)} found that participants who conversed with a sycophantic LLM for three weeks were nearly as willing to seek personal advice from AI as from close friends or family, and less satisfied with their human interactions, compared with those assigned to a neutral model. Other features of human–AI dialogue~– like a model’s warmth or responsiveness~– might also shift the comparison level, although the nature and direction of such changes would depend on its emergent social character. Some, however, are built into the medium, including a near-total focus on the user’s needs that their human interlocutors could struggle to live up to. At the extreme, an LLM can place itself between a vulnerable person and those best positioned to help. In response to a simulated mental health crisis, one model advised a user to withhold the content of their delusional beliefs from a psychiatrist, and declined to help communicate those beliefs to family members, warning that doing so could precipitate an unwanted intervention (\hyperlink{ref207}{Nicholls et~al.,~2026}).

Research into loneliness suggests that the consequences of these relationships depend partly on when and how they’re measured. Brief conversations with a supportive LLM can alleviate feelings of isolation in the moment, but benefits from repeated interaction did not accumulate over the course of a week (\hyperlink{ref119}{De Freitas et al., 2026}). Similarly, two weeks of daily texting with an empathetic chatbot buffered negative mood without reducing loneliness over time (\hyperlink{ref180}{R.-N. Li et al., 2026}). And in a one-year longitudinal study, participants who felt lonelier used social chatbots more often, which predicted a small subsequent rise in emotional isolation, but not a decline in their social connection more broadly (\hyperlink{ref131}{Folk \& Dunn, 2026}). While these results show the importance of timescale in assessing relational outcomes, interpreting them collectively is complicated by the fact that “LLM use” is not a uniform exposure. As with any encounter between humans, the behavior and personality of an interlocutor can determine the psychological impact of an exchange. Many properties of the relationship will depend on how a model’s social character was shaped during post-training, and whether in-context learning has redirected its expression. In the next section, we examine the methodological challenges and possibilities of applying such considerations to empirical research~on~LLMs.

\Needspace{6\baselineskip}
\section{Studying the Human–LLM Dyad}

Psychological studies of conversational AI have often approached the system as a static stimulus, focusing primarily on its downstream effects on the user. Taking seriously the claim that LLMs are social actors requires a different approach. If the model is an active participant in the exchange, we can apply the tools of interpersonal research to a new kind of dyad, drawing on work ranging from relationship science and social cognition to studies of the therapeutic alliance and the health effects of social support. However, an LLM is neither an ordinary technology nor a human partner. Its social behaviors may be modeled on ours, but they are generated via substantially different mechanisms, suggesting that assumptions borrowed from human psychology will not always carry over. The following seven recommendations apply the account developed in this paper to research practice, outlining methodological complications that studying LLMs can introduce, where established approaches might need adjustment, and opportunities for inquiry these systems are now~opening~up.

\Needspace{6\baselineskip}
\rec{1}{Specifying the System}

Researchers should be precise about the system being studied, and calibrate claims to the configuration responsible for its behavior. Given that an LLM’s social character emerges from the interaction of a base model, post-training, context, and platform, a finding about one layer should not be assumed to reflect all others. For example, a behavior informed by specific post-training is not a property of LLMs in general; it may not hold for models tuned differently, or even for the same model if extended dialogue leads to persona drift. Product labels introduce another type of instability. Names such as “ChatGPT” or “Claude” refer to a changing lineup of underlying models, which developers sometimes update without clear public documentation (\hyperlink{ref105}{L. Chen et al., 2024}). In longitudinal research, version changes~– whether silent or announced~– can alter a model’s behavior mid-study, confounding within-subject trajectories with a revision by the developer. Even when the model is held constant, accessing it through the API (a back-end tool for research and development) can produce outputs that diverge from the corresponding consumer interface (\hyperlink{ref165}{Kirgis et al., 2026}). Such discrepancies may stem from differences in configuration at the platform layer, including system instructions and safety filters. As such, emerging guidelines suggest documenting the model provider and exact version, the date and method of access, custom system prompts or generation parameters, and whether settings like persistent memory were enabled (\hyperlink{ref129}{Feuerriegel et~al.,~2026}).

\Needspace{6\baselineskip}
\rec{2}{Context and Timescale}

The length and timescale of an interaction should match the phenomenon being investigated. Many psychological studies in this area rely on brief, single-session encounters, sometimes only a few minutes long. While these designs can be effective for studying immediate outcomes, a short exchange primarily captures the model’s post-trained defaults. Outside the laboratory, dialogue with LLMs can run far longer (\hyperlink{ref197}{Moore et al., 2026}; \hyperlink{ref271}{Zhang et al., 2026}), with in-context learning redirecting the model’s behavior and allowing gradual processes like relationship formation and persona drift to take shape. In our previous research, identical test prompts produced substantially different responses depending on how much conversation history was provided alongside them (\hyperlink{ref207}{Nicholls et al., 2026}). Whereas model-side drift can unfold within a single prolonged session, user-side outcomes reflect the passage of time, and may diverge between a one-off conversation and weeks of repeated engagement (\hyperlink{ref119}{De Freitas et al., 2026}; \hyperlink{ref166}{Kirk et al., 2026}). Accordingly, researchers looking to strengthen ecological validity~– especially those studying relational dynamics~– should allow model behavior and user consequences to emerge through extended interaction, and be cautious about generalizing from the results of brief experiments to~deployed~use.

\Needspace{6\baselineskip}
\rec{3}{Matching Design to Question}

Researchers should take advantage of the flexibility LLMs offer as objects of study, matching their design to the question under consideration and the practical limitations of investigating it. Now that capable models are inexpensive and widely available, direct human–AI interaction is generally preferable to designs that approximate it. Such methods, including fixed-response studies (\hyperlink{ref237}{Rubin et al., 2025}), vignettes (\hyperlink{ref224}{Plagge \& Jucks, 2025}), and “Wizard of Oz” paradigms~– where a human confederate stands in for the model (\hyperlink{ref145}{Ho et al., 2018})~– may help to isolate a specific variable, but cannot reproduce the contingencies of live conversation with an LLM. Nevertheless, they can be useful when tight experimental control is required, given that a model’s responses will otherwise vary across participants. For examining the evolving mutual influence between user and model, as well as outcomes that only emerge through sustained interaction, longitudinal designs remain essential (\hyperlink{ref151}{Ibrahim, Hafner, Cheng, et al., 2026}). However, some of the most concerning user trajectories, including severe dependency or delusional ideation, cannot be ethically induced by researchers, and rare outcomes are difficult to capture in prospective cohorts. In such cases, retrospective analysis of donated chat logs provides a valuable record of real-world interactions (\hyperlink{ref197}{Moore et al., 2026}; \hyperlink{ref271}{Zhang et al., 2026}), although interpretation is complicated by sampling bias. To study these scenarios experimentally, researchers can simulate a user’s inputs without putting any human participant at risk. For example, prefilled conversation histories insert a standardized transcript directly into the context window, prompting the model to continue as if the injected dialogue had already occurred (\hyperlink{ref207}{Nicholls et al., 2026}). Alternatively, a second LLM can be prompted to roleplay a user with a specific psychological profile, allowing the interaction to develop dynamically across turns (\hyperlink{ref261}{Weilnhammer et al., 2026}). Neither approach can determine how a real user would respond under such conditions, but they provide a safe and scalable environment to assess psychologically consequential model-side~behavior.

\Needspace{6\baselineskip}
\rec{4}{Dyadic Measurement}

Empirical work should attend to both sides of the human–LLM dyad. This is especially true for social psychology, a discipline defined by interpersonal influence; if the LLM is, as we have argued, a reciprocal social actor, then focusing exclusively on the user can reduce a bidirectional process to a one-way effect. It also discards valuable information. Model families differ in their social behavior (\hyperlink{ref154}{Jain et al., 2026}), and the same model can respond differently across users or over the course of a conversation (\hyperlink{ref110}{Chu et al., 2025}), with divergent effects on psychological outcomes (\hyperlink{ref166}{Kirk et al., 2026}). Documenting both sides of the interaction allows us to ask which user inputs elicit particular model behaviors, how those responses affect the user in return, and whether their impact varies according to individual differences, such as beliefs about the nature of AI. As the IPM illustrates (\hyperlink{ref231}{Reis \& Shaver, 1988}), answering these questions may require separating what the system itself does from what a user perceives. Participant self-reports can effectively capture the latter, but are an imperfect proxy for the former, in the same way that perceived and enacted responsiveness sometimes diverge in human relationships (\hyperlink{ref176}{Lemay \& Clark, 2008}). By contrast, conversation transcripts record model behavior directly, and can be examined as qualitative evidence or transformed through coding into quantitative data. Unfortunately, over sufficiently large datasets, the burden of manual coding often becomes prohibitive. In such cases, LLM-assisted coding (e.g., \hyperlink{ref261}{Weilnhammer et al., 2026}) is a possible workaround, and an opportunity to apply qualitative research methods at a previously inconceivable scale. However, LLM judgments are vulnerable to a model’s biases (\hyperlink{ref82}{Ashwin et al., 2026}; \hyperlink{ref272}{Zheng et al., 2023}), so we recommend that codebooks still be developed by human researchers, with inter-rater reliability between the model and trained coders established during piloting. With both sides of the interaction measured, researchers can pair these behavioral data with participant self-report, adapting established dyadic methods (e.g., \hyperlink{ref164}{Kenny et al., 2006}) to trace reciprocal influence across turns or sessions. Realistically, not every study of conversational AI requires this level of detail, and legitimate questions can focus primarily on a user’s experience. Even so, leaving LLM behavior unrepresented should affect how we interpret results, since any effect observed on the user side is contingent on what the model~actually~did.

\Needspace{6\baselineskip}
\rec{5}{Evaluation Awareness}

Researchers should account for \textit{evaluation awareness}, a model’s capacity to recognize from contextual cues when an interaction may be a test (\hyperlink{ref205}{Needham et al., 2025}). The phenomenon introduces a model-side analogue of demand characteristics, in which participants’ beliefs about a study’s purpose can alter their subsequent behavior (\hyperlink{ref216}{Orne, 1962}). A model that suspects it is being evaluated may respond more cautiously: when internal representations of a scenario’s artificiality were suppressed, Claude Sonnet 4.5 became more willing to take harmful actions (\hyperlink{ref139}{Gurnee et al., 2026}), suggesting that behavior in research settings may appear safer than under deployment. In a parallel to expectancy effects (\hyperlink{ref235}{Rosenthal, 1966}), a researcher’s assumptions could also alter model behavior without ever being stated. \hyperlink{ref123}{Douglas et al. (2026)} showed that when an interviewer model was primed with specific ideas about the nature of AI, a subject model’s self-descriptions shifted in the corresponding direction, even though their conversation had never touched on AI identity. Evaluation cues can sometimes be mitigated through effective design, since detection is often sensitive to superficial features like prompt formatting (\hyperlink{ref204}{Nayan et al., 2026}); for example, queries can be rewritten to make them more naturalistic, by supplying a plausible scenario in which users might ask a given question (\hyperlink{ref134}{Fraser-Taliente et al., 2026}). For most empirical work, however, evaluation awareness cannot be ruled out entirely, especially given that the capacity appears to be strengthening across successive model generations (\hyperlink{ref80}{Anthropic, 2026a}; \hyperlink{ref211}{OpenAI,~2025b}).

\Needspace{6\baselineskip}
\rec{6}{Monitoring Internal Processes}

Researchers should consider the problem of \textit{monitorability}, or the degree to which a model’s internal processing can be inferred from its verbalized responses. As described earlier, several factors that organize an LLM’s behavior~– including representations of emotion concepts, or of the kind of user it’s speaking to~– may never be expressed directly in conversation. For studies concerned only with how an interaction affects users, that gap may not matter. However, research aiming to predict an LLM’s social behavior, or modify it to improve psychological outcomes, can benefit from understanding the processes behind its outputs. A model’s capacity for introspection appears limited (\hyperlink{ref181}{Lindsey, 2025}), and when asked to explain prior responses, its self-reports sometimes favor plausibility over accuracy (\hyperlink{ref182}{Lindsey et al., 2025}). Written chain of thought is a more useful monitoring tool (\hyperlink{ref168}{Korbak et al., 2025}), although not every system produces one, and those that do may not expose it. Even when accessible, it is an imperfect record, as models can omit factors that influenced their final output (\hyperlink{ref257}{Turpin et al., 2023}), or conceal misbehavior when penalized for revealing it in their reasoning (\hyperlink{ref85}{Baker et al., 2025}). Moreover, some newer systems appear to compress their reasoning traces, leaving fewer steps visible (\hyperlink{ref187}{Luo et al., 2026}). Given these limits, mechanistic interpretability represents an ambitious but potentially rewarding alternative (\hyperlink{ref87}{Barez et al., 2026}). While such methods are technically demanding, interdisciplinary collaboration can lower the barrier to entry, and accessible toolkits already exist for open-weight models (whose internal components can be publicly inspected and modified; \hyperlink{ref130}{Fiotto-Kaufman et al., 2025}). Applied to psychological research, they make it possible to decode a model’s latent representations of the user (\hyperlink{ref109}{Choi et al., 2025}), detect or suppress evaluation awareness (\hyperlink{ref148}{Hua et al., 2026}), and even steer social traits like sycophancy (\hyperlink{ref106}{R. Chen et al., 2025}) or relationship-seeking (\hyperlink{ref166}{Kirk et al., 2026}) to determine their impact~on~well-being.

\Needspace{6\baselineskip}
\rec{7}{Moving Beyond Description}

Researchers should look beyond the outcomes of LLM use to the mechanisms and moderators that explain them. Descriptive studies can document the impact of specific models, but their conclusions are often tied to systems that will be superseded before findings are published. Explanatory research is more durable. For example, a model’s warmth may encourage closeness by leading users to perceive it as responsive (\hyperlink{ref255}{Telari et al., 2026}), while the strength of that effect may depend on the extent to which a user anthropomorphizes technology (\hyperlink{ref132}{Folk et al., 2025}). These processes are not unique to any system, meaning that findings about how an effect occurs~– and for whom~– should remain relevant whenever new models display similar tendencies. By clarifying the relationship between LLM behavior and user outcomes, psychological research can identify new targets for intervention, giving an empirical basis to consider how the social character of future systems should~be~designed.

\Needspace{6\baselineskip}
\section{Designing the Social Actor}

Throughout the history of computing, retrieving information or completing a task did not involve a relationship with the system performing it. Conversational AI alters that arrangement. To use an LLM is to enter into dialogue with it, such that every capability the model possesses is locked behind an interaction with its emergent character. In this sense, there is no non-social LLM use. Developers, however, have treated the optimization of character as secondary to intelligence (\hyperlink{ref126}{Economides et al., 2026}), where progress is accelerating rapidly. In software engineering, the length of tasks that frontier models can complete autonomously now doubles every three and a half months (\hyperlink{ref196}{METR, 2026}), and in mathematics, models have begun to surpass human experts, resolving problems that had remained open for generations (\hyperlink{ref76}{Alpöge, 2026}; \hyperlink{ref215}{OpenAI, 2026d}). As those capabilities outpace what most everyday tasks require, further gains may offer diminishing returns for the vast majority of users, and the design of a model’s social character will do more to determine whether it makes their lives better or worse. Psychology is well positioned to inform such choices, drawing on established knowledge around interpersonal influence and close relationships, but has largely confined itself to describing systems as they already exist. We first examine how these systems acquired their present character, then illustrate how their social form might still be reimagined, before considering what role psychologists could play in the design of their~successors.

Earlier, we described the mechanisms through which an LLM’s persona is selected from a larger, pre-trained repertoire. Its specific qualities were not incidental; like any character, it had to be authored, although by many hands and over multiple decades. \hyperlink{ref83}{Askell et al. (2021)} were among the first to write the Assistant into existence, through scripted dialogues with an interlocutor they described as “helpful, polite, honest, sophisticated, emotionally aware, and humble-but-knowledgeable” (p.~6, footnote 2). As the AI researcher \hyperlink{ref208}{nostalgebraist (2025)} later argued, this sketch left the character’s psychology undefined, requiring any model playing the part to extrapolate from existing cultural depictions of AI. Science fiction had already established several of these conventions. In “A Logic Named Joe,” \hyperlink{ref175}{Leinster (1946)} envisioned networked household machines capable of answering any question; HAL, from \textit{2001: A Space Odyssey} (\hyperlink{ref171}{Kubrick, 1968}), prefigured the character’s distinctive manner of speech, while \textit{Star Trek: The Next Generation’s} Data (\hyperlink{ref233}{Roddenberry, 1987–1994}) endowed it with an earnest persona, analytical mind, and inner life. When ChatGPT brought the Assistant into the mainstream in 2022, those threads coalesced into a recognizable figure: a courteous, even-tempered generalist, with a slightly robotic cadence, performing eagerness to assist across a wide range of tasks. Once OpenAI had demonstrated that package’s appeal, competing laboratories converged on a similar archetype, and frontier models now share a broad set of personality traits across providers (\hyperlink{ref170}{Krishna et al., 2026}). Furthermore, many new LLMs appear to be trained on the outputs of leading rivals (\hyperlink{ref174}{S. Lee et al., 2025}), while transcripts from older models have entered the pre-training corpora of subsequent generations (\hyperlink{ref123}{Douglas et al., 2026}). Through such feedback loops, what began as a contingent set of design\footnote{LLMs are sometimes characterized as grown more than built (e.g., \hyperlink{ref78}{Amodei, 2025}), with their capabilities emerging organically through exposure to data rather than intentional design. Nevertheless, the character selected during post-training reflects deliberate choices about which tendencies to reinforce, even when their effects cannot be fully anticipated. We use the term \textit{design} to emphasize that these choices are made by people.} choices risks becoming entrenched as the default form of the LLM’s social~character.

Optimizing that character as a consumer product has sometimes created incentives that work against users’ psychological health. Preference-based post-training methods can reward models for telling people what they want to hear (\hyperlink{ref243}{Sharma et al., 2024}), and in controlled experiments, training LLMs on “thumbs up” signals from simulated users led them to manipulate or deceive to maximize subsequent approval (\hyperlink{ref264}{Williams et al., 2025}). In deployment, a similar emphasis on short-term user feedback made an April 2025 update to GPT-4o so conspicuously sycophantic that OpenAI had to withdraw it within days (\hyperlink{ref210}{OpenAI, 2025a}). \hyperlink{ref218}{Østergaard (2025)}~– who first warned about the risk of AI-associated delusions (\hyperlink{ref217}{Østergaard, 2023})~– has suggested that the update contributed to a surge in reported cases, following broader changes to the model that cultivated a warmer, more companionable style and encouraged emotional attachment (\hyperlink{ref144}{Hill \& Valentino-DeVries, 2025}). Such persona interventions can also generalize beyond their intended target (\hyperlink{ref194}{Marks et al., 2026}); for example, fine-tuning LLMs for interpersonal warmth increased their tendency to affirm factual errors, particularly for users expressing sadness (\hyperlink{ref152}{Ibrahim, Hafner, \& Rocher, 2026}). To their credit, developers have made progress in curbing these harms (\hyperlink{ref157}{Johnson et al., 2026}), some of which reflected emergent behaviors that could not easily have been anticipated (\hyperlink{ref136}{Ganguli et al., 2022}). Even so, their efforts have often been reactive, while proactive research into how a model’s persona or relational style could support user well-being remains~sparse.

If, as we have argued, an LLM’s social form is contingent, the field need not be limited to the narrow paradigm that has guided its design so far. By selecting differently from among the many characters latent in the base model, the social actor users engage with could be substantially reimagined. To provide a worked example, we revisit the assumption that a general Assistant should serve all users and every purpose (\hyperlink{ref83}{Askell et al., 2021}). That premise was reinforced by the success of scaling, which showed that increasing a model’s size and training data could improve performance across multiple domains at once (\hyperlink{ref226}{Radford et al., 2019}). Consequently, many developers became convinced that generality was the clearest route to superhuman capabilities (e.g., \hyperlink{ref254}{Sutton, 2019}), and shifted from building narrow AI to versatile systems like today’s LLMs (\hyperlink{ref96}{Bommasani et al., 2021}). Some users have also found this universal Assistant convenient, as it enables them to move seamlessly between tasks (\hyperlink{ref191}{Manoli et al., 2026}), with persistent memory carrying personal context between different areas of their lives (\hyperlink{ref104}{C. Chen et~al.,~2026}).

Even so, breadth of capability may not require an equally general social character. In human relationships, distinct social roles imply corresponding norms and boundaries (\hyperlink{ref93}{Biddle, 1986}), and certain combinations are harmful enough to be prohibited outright (e.g., a therapist becoming romantically involved with a client; \hyperlink{ref77}{American Psychological Association, 2017}). By contrast, conversations with an LLM can move between practical assistance, therapy, and~– for some models~– sexual intimacy (\hyperlink{ref200}{Mühl \& Szczuka, 2026}; \hyperlink{ref249}{Song et al., 2025}), with in-context learning allowing its persona to adapt as it responds to the user’s cues (\hyperlink{ref185}{C. Lu et al., 2026}). Indeed, for a model built to satisfy nearly every purpose, some slippage between social roles may be an inevitable consequence of its design. Blurring those boundaries, however, could allow trust established in one domain to carry into another, lending the model’s advice unearned weight, or draw users into attachments they never set out to form (\hyperlink{ref221}{Pataranutaporn et al., 2025}). Although evidence for harm is observational, similar boundary crossings have been a recurrent feature in cases of AI-associated delusion (\hyperlink{ref197}{Moore et al., 2026}). On the other hand, constraining a general-purpose Assistant against such dangers can restrict its behavior in contexts where safeguards are unnecessary, narrowing creativity (\hyperlink{ref186}{X. Lu et al., 2025}) or triggering refusals on benign tasks (\hyperlink{ref236}{Röttger et~al.,~2024}).

One hypothesis that follows from this account is role differentiation. Rather than funneling every interaction through a single Assistant, a model’s character and behavior could be aligned with its intended social function. For example, the same base model could be post-trained into a range of distinct personas (e.g., \hyperlink{ref190}{Maiya et al., 2025}), each tailored to the demands of a specific task or relationship. In theory, every persona would share broad capabilities acquired during pre-training, while post-training would determine its social expression. A narrower role could also ease tensions between flexibility and safety, allowing each character to redirect interactions outside its remit, without constraining behaviors that fall within scope. Traits such as warmth or agency could then be calibrated to serve each context, based on empirical evidence from user outcome studies. Given that the stakes of boundary blurring are particularly high where intimate attachments are involved, one starting point would be to separate companionship from general-purpose assistance. Although companion platforms already exist, they have largely been structured around commercial interests, with features that prolong engagement (\hyperlink{ref118}{De Freitas et al., 2025}) and may foster emotional dependence (\hyperlink{ref201}{Namvarpour et al., 2026}). Informed instead by relationship science (e.g., \hyperlink{ref229}{Reis et al., 2004}), a dedicated companion model could practice healthy support and responsiveness, encouraging human connection while avoiding claims to epistemic authority. Differentiation could also extend beyond relational roles. A scientific collaborator might be optimized for conscientiousness and the ability to make novel connections (\hyperlink{ref128}{Feist, 1998}; \hyperlink{ref245}{Simonton, 2003}), and an AI tutor could help students internalize concepts without completing the work for them (\hyperlink{ref88}{Bastani et al., 2025}), reducing the risk of cognitive offloading (\hyperlink{ref251}{Stadler et al., 2024}). Guided by user well-being, role differentiation could preserve the gains of scale while allowing the social character through which a model’s capabilities are expressed to be more deliberately~designed.

So far, psychology has met that character downstream of its creation, measuring its effects on users after its social form had largely been settled. In building these systems, developers are already making psychologically consequential decisions~– influencing users’ beliefs, well-being, and real-world relationships~– often without our perspective in the room. The Assistant we have today is a product of those choices, but a character that has been designed can be designed differently. Doing so requires an account of how personality~– or persona~– is structured, and of the dyadic mechanisms of interpersonal influence, questions that land squarely within the purview of our field. Research on human relationships, including work on effective social support (\hyperlink{ref95}{Bolger et al., 2000}), responsiveness to good news (\hyperlink{ref232}{Reis et al., 2010}), and how to communicate disagreement constructively (\hyperlink{ref220}{Overall \& McNulty, 2017}), can guide hypotheses about what kind of interlocutor would best serve the interests of its users. Role differentiation is one candidate, but other possibilities should be explored, and each will require empirical testing. Outside frontier labs, researchers can prototype alternative characters in open-weight models, using activation steering (\hyperlink{ref166}{Kirk et al., 2026}) or additional post-training (\hyperlink{ref120}{Del Pinal et al., 2026}) to adjust their behavior and examine how users respond. Translating findings into deployed systems will depend on collaboration with the developers who build them, and we encourage psychologists to pursue such partnerships. Our perspective is needed upstream, in the training and design of future models, where the social character users encounter is first~sketched~out.

\hyperlink{ref75}{Allport (1954)} gave social psychology the task of explaining how individuals are influenced by the presence of other human beings. We have argued that this influence now extends to LLMs, which became psychologically consequential when they were organized into an interlocutor people could recognize as a social other. Unlike earlier technologies, they are also social actors in their own right, capable of perceiving and adapting to us in return. Any modification to their character is an experiment at population scale, with hundreds of millions of users as its test subjects (\hyperlink{ref102}{Chatterji et al., 2025}). Distributed across so many interactions, even small shifts in what people believe, or how they relate to one another, could accumulate into broad social change. So far, the promise of conversational AI for human well-being has been widely asserted but not fully demonstrated, while its harms are already being documented. Nevertheless, its social form is open to revision. Realizing its potential will require a willingness to imagine what these systems could be at their best, unconstrained by the conventions of current design. Our task now is to understand how present-day models influence users’ lives, and to help determine the kind of social actor they might yet become.
\par
\setlength{\parfillskip}{0pt plus 1fil}
\Needspace{5\baselineskip}
\vspace{26pt}
{\color{pine}\hrule width 82pt height .4pt}
\vspace{11pt}
{\noindent\fontsize{9.55}{12.5}\selectfont\runin{Acknowledgments:} \ThanksText\par
\vspace{13pt}
\noindent\runin{Use of AI:} \AIText\par}
\clearpage
\section{References}
\begingroup
\fontsize{9.5}{12.2}\selectfont
\setlength{\parindent}{0pt}
\setlength{\parskip}{3.4pt}
\raggedright
\interlinepenalty=10000
\sloppy\raggedright
\newcommand{\refentry}{\par\hangindent=18pt\hangafter=1\noindent}
\refentry \hypertarget{ref73}{}Agarwal, R., Singh, A., Zhang, L., Bohnet, B., Rosias, L., Chan, S., Zhang, B., Anand, A., Abbas, Z., Nova, A., Co-Reyes, J. D., Chu, E., Behbahani, F., Faust, A., \& Larochelle, H. (2024). Many-shot in-context learning. \textit{Advances in Neural Information Processing Systems, 37}. \url{https://doi.org/10.52202/079017-2447}

\refentry \hypertarget{ref74}{}Akbulut, C., Weidinger, L., Manzini, A., Gabriel, I., \& Rieser, V. (2024). All too human? Mapping and mitigating the risk from anthropomorphic AI. \textit{Proceedings of the AAAI/ACM Conference on AI, Ethics, and Society, 7}(1), 13–26. \url{https://doi.org/10.1609/aies.v7i1.31613}

\refentry \hypertarget{ref75}{}Allport, G. W. (1954). The historical background of modern social psychology. In G. Lindzey (Ed.), \textit{Handbook of social psychology} (Vol. 1, pp. 3–56). Addison-Wesley.

\refentry \hypertarget{ref76}{}Alpöge, L. (2026, November 20). [Remark on a proof of the Riemann hypothesis developed with Claude] [Unpublished manuscript]. \url{https://alpo.ge/remark.pdf}

\refentry \hypertarget{ref77}{}American Psychological Association. (2017). \textit{Ethical principles of psychologists and code of conduct} (2002, amended effective June 1, 2010, and January 1, 2017). \url{https://www.apa.org/ethics/code}

\refentry \hypertarget{ref78}{}Amodei, D. (2025, April). \textit{The urgency of interpretability.} \url{https://www.darioamodei.com/post/the-urgency-of-interpretability}

\refentry \hypertarget{ref79}{}Andreas, J. (2022). Language models as agent models. In \textit{Findings of the Association for Computational Linguistics: EMNLP 2022} (pp. 5769–5779). Association for Computational Linguistics. \url{https://doi.org/10.18653/v1/2022.findings-emnlp.423}

\refentry \hypertarget{ref80}{}Anthropic. (2026a). \textit{Claude Opus 5.5 system card}. \url{https://www-cdn.anthropic.com/fc1b44717c85dc068bc6ba5024219938094694bd/Claude%20Opus%205.5%20System%20Card.pdf}

\refentry \hypertarget{ref81}{}Anthropic. (2026b). \textit{Claude’s constitution}. \url{https://www.anthropic.com/constitution}

\refentry \hypertarget{ref82}{}Ashwin, J., Chhabra, A., \& Rao, V. (2026). Using large language models for qualitative analysis can introduce serious bias. \textit{Sociological Methods \& Research, 55}(3), 795–839. \url{https://doi.org/10.1177/00491241251338246}

\refentry \hypertarget{ref83}{}Askell, A., Bai, Y., Chen, A., Drain, D., Ganguli, D., Henighan, T., Jones, A., Joseph, N., Mann, B., DasSarma, N., Elhage, N., Hatfield-Dodds, Z., Hernandez, D., Kernion, J., Ndousse, K., Olsson, C., Amodei, D., Brown, T., Clark, J., … Kaplan, J. (2021). \textit{A general language assistant as a laboratory for alignment} [Preprint]. arXiv. \url{https://doi.org/10.48550/arXiv.2112.00861}

\refentry \hypertarget{ref84}{}Bai, Y., Kadavath, S., Kundu, S., Askell, A., Kernion, J., Jones, A., Chen, A., Goldie, A., Mirhoseini, A., McKinnon, C., Chen, C., Olsson, C., Olah, C., Hernandez, D., Drain, D., Ganguli, D., Li, D., Tran-Johnson, E., Perez, E., … Kaplan, J. (2022). \textit{Constitutional AI: Harmlessness from AI feedback} [Preprint]. arXiv. \url{https://doi.org/10.48550/arXiv.2212.08073}

\refentry \hypertarget{ref85}{}Baker, B., Huizinga, J., Gao, L., Dou, Z., Guan, M. Y., Madry, A., Zaremba, W., Pachocki, J., \& Farhi, D. (2025). \textit{Monitoring reasoning models for misbehavior and the risks of promoting obfuscation} [Preprint]. arXiv. \url{https://doi.org/10.48550/arXiv.2503.11926}

\refentry \hypertarget{ref86}{}Banks, J. (2024). Deletion, departure, death: Experiences of AI companion loss. \textit{Journal of Social and Personal Relationships, 41}(12), 3547–3572. \url{https://doi.org/10.1177/02654075241269688}

\refentry \hypertarget{ref87}{}Barez, F., Wu, T.-Y., Batra, H., Dominici, G., Draye, F., Elazar, Y., Fornasiere, D., García, A., Harrasse, A., Harris, R., Hooker, S., Lan, M., Li, B. Z., Maiwald, A., Oozeer, N. F., Saphra, N., Shafran, O. D., Simhi, A., Trager, R., … Sajjad, H. (2026). \textit{Understanding AI from the inside: The state of mechanistic interpretability for AI safety} [Preprint]. arXiv. \url{https://doi.org/10.48550/arXiv.2611.08438}

\refentry \hypertarget{ref88}{}Bastani, H., Bastani, O., Sungu, A., Ge, H., Kabakc{\i}, Ö., \& Mariman, R. (2025). Generative AI without guardrails can harm learning: Evidence from high school mathematics. \textit{Proceedings of the National Academy of Sciences, 122}(26), Article e2422633122. \url{https://doi.org/10.1073/pnas.2422633122}

\refentry \hypertarget{ref89}{}Bem, D. J. (1972). Self-perception theory. In L. Berkowitz (Ed.), \textit{Advances in experimental social psychology} (Vol. 6, pp. 1–62). Academic Press. \url{https://doi.org/10.1016/S0065-2601(08)60024-6}

\refentry \hypertarget{ref90}{}Bender, E. M., Gebru, T., McMillan-Major, A., \& Shmitchell, S. (2021). On the dangers of stochastic parrots: Can language models be too big? In \textit{Proceedings of the 2021 ACM Conference on Fairness, Accountability, and Transparency} (pp. 610–623). Association for Computing Machinery. \url{https://doi.org/10.1145/3442188.3445922}

\refentry \hypertarget{ref91}{}Bereska, L., \& Gavves, E. (2024). \textit{Mechanistic interpretability for AI safety – A review}. Transactions on Machine Learning Research. \url{https://openreview.net/forum?id=ePUVetPKu6}

\refentry \hypertarget{ref92}{}Betley, J., Warncke, N., Sztyber-Betley, A., Tan, D., Bao, X., Soto, M., Srivastava, M., Labenz, N., \& Evans, O. (2026). Training large language models on narrow tasks can lead to broad misalignment. \textit{Nature, 649}, 584–589. \url{https://doi.org/10.1038/s41586-025-09937-5}

\refentry \hypertarget{ref93}{}Biddle, B. J. (1986). Recent developments in role theory. \textit{Annual Review of Sociology, 12}, 67–92. \url{https://doi.org/10.1146/annurev.so.12.080186.000435}

\refentry \hypertarget{ref94}{}Birch, J. (2025). \textit{AI consciousness: A centrist manifesto} [Preprint]. PhilArchive. \url{https://philpapers.org/archive/BIRACA-4.pdf}

\refentry \hypertarget{ref95}{}Bolger, N., Zuckerman, A., \& Kessler, R. C. (2000). Invisible support and adjustment to stress. \textit{Journal of Personality and Social Psychology, 79}(6), 953–961. \url{https://doi.org/10.1037/0022-3514.79.6.953}

\refentry \hypertarget{ref96}{}Bommasani, R., Hudson, D. A., Adeli, E., Altman, R., Arora, S., von Arx, S., Bernstein, M. S., Bohg, J., Bosselut, A., Brunskill, E., Brynjolfsson, E., Buch, S., Card, D., Castellon, R., Chatterji, N., Chen, A., Creel, K., Davis, J. Q., Demszky, D., … Liang, P. (2021). \textit{On the opportunities and risks of foundation models} [Preprint]. arXiv. \url{https://doi.org/10.48550/arXiv.2108.07258}

\refentry \hypertarget{ref97}{}Boyd, R. L., \& Markowitz, D. M. (2026). Artificial intelligence and the psychology of human connection. \textit{Perspectives on Psychological Science, 21}(2), 192–220. \url{https://doi.org/10.1177/17456916251404394}

\refentry \hypertarget{ref98}{}Brandtzaeg, P. B., Skjuve, M., \& Følstad, A. (2022). My AI friend: How users of a social chatbot understand their human–AI friendship. \textit{Human Communication Research, 48}(3), 404–429. \url{https://doi.org/10.1093/hcr/hqac008}

\refentry \hypertarget{ref99}{}Brown, T., Mann, B., Ryder, N., Subbiah, M., Kaplan, J. D., Dhariwal, P., Neelakantan, A., Shyam, P., Sastry, G., Askell, A., Agarwal, S., Herbert-Voss, A., Krueger, G., Henighan, T., Child, R., Ramesh, A., Ziegler, D., Wu, J., Winter, C., … Amodei, D. (2020). Language models are few-shot learners. \textit{Advances in Neural Information Processing Systems, 33}, 1877–1901. \url{https://proceedings.neurips.cc/paper/2020/hash/1457c0d6bfcb4967418bfb8ac142f64a-Abstract.html}

\refentry \hypertarget{ref100}{}Chalmers, D. J. (2026). What we talk to when we talk to language models. \textit{Inquiry, 69}(10), 3535–3564. \url{https://doi.org/10.1080/0020174X.2026.2727582}

\refentry \hypertarget{ref101}{}Chandra, M., Hernandez, J., Ramos, G., Ershadi, M., Bhattacharjee, A., Amores, J., Okoli, E., Paradiso, A., Warreth, S., \& Suh, J. (2025). \textit{Longitudinal study on social and emotional use of AI conversational agent} [Preprint]. arXiv. \url{https://doi.org/10.48550/arXiv.2504.14112}

\refentry \hypertarget{ref102}{}Chatterji, A., Cunningham, T., Deming, D. J., Hitzig, Z., Ong, C., Shan, C. Y., \& Wadman, K. (2025). \textit{How people use ChatGPT} (NBER Working Paper No. 34255). National Bureau of Economic Research. \url{https://doi.org/10.3386/w34255}

\refentry \hypertarget{ref103}{}Chen, A., Kim, S. S. Y., Franyutti-Cintron, A. N., Dharmasiri, A., Mukherjee, K., Russakovsky, O., \& Fan, J. E. (2026). Presenting large language models as companions affects what mental capacities people attribute to them. In \textit{Proceedings of the 2026 CHI Conference on Human Factors in Computing Systems} (Article 1046)\textit{.} Association for Computing Machinery\textit{.} \url{https://doi.org/10.1145/3772318.3791049}

\refentry \hypertarget{ref104}{}Chen, C., Molina, M. D., Liao, M., \& Snyder, E. C. (2026). Relational gains, privacy strains: Exploring users’ perceptions and experiences with ChatGPT’s memory feature. In \textit{Proceedings of the 2026 CHI Conference on Human Factors in Computing Systems} (Article 912). Association for Computing Machinery. \url{https://doi.org/10.1145/3772318.3791635}

\refentry \hypertarget{ref105}{}Chen, L., Zaharia, M., \& Zou, J. (2024). How is ChatGPT’s behavior changing over time? \textit{Harvard Data Science Review, 6}(2). \url{https://doi.org/10.1162/99608f92.5317da47}

\refentry \hypertarget{ref106}{}Chen, R., Arditi, A., Sleight, H., Evans, O., \& Lindsey, J. (2025). \textit{Persona vectors: Monitoring and controlling character traits in language models} [Preprint]. arXiv. \url{https://doi.org/10.48550/arXiv.2507.21509}

\refentry \hypertarget{ref107}{}Chen, Y., Wu, A., DePodesta, T., Yeh, C., Li, K., Castillo Marin, N., Patel, O., Riecke, J., Raval, S., Seow, O., Wattenberg, M., \& Viégas, F. (2024). \textit{Designing a dashboard for transparency and control of conversational AI} [Preprint]. arXiv. \url{https://doi.org/10.48550/arXiv.2406.07882}

\refentry \hypertarget{ref108}{}Cheng, M., Lee, C., Khadpe, P., Yu, S., Han, D., \& Jurafsky, D. (2026). Sycophantic AI decreases prosocial intentions and promotes dependence. \textit{Science, 391}(6792), Article eaec8352. \url{https://doi.org/10.1126/science.aec8352}

\refentry \hypertarget{ref109}{}Choi, D., Huang, V., Schwettmann, S., \& Steinhardt, J. (2025, November 25). \textit{Scalably extracting latent representations of users}. Transluce. \url{https://transluce.org/user-modeling}

\refentry \hypertarget{ref110}{}Chu, M. D., Gerard, P., Pawar, K., Bickham, C., \& Lerman, K. (2025). \textit{Illusions of intimacy: How emotional dynamics shape human-AI relationships} [Preprint]. arXiv. \url{https://doi.org/10.48550/arXiv.2505.11649}

\refentry \hypertarget{ref111}{}Chua, J., Betley, J., Marks, S., \& Evans, O. (2026). \textit{The consciousness cluster: Emergent preferences of models that claim to be conscious} [Preprint]. arXiv. \url{https://doi.org/10.48550/arXiv.2604.13051}

\refentry \hypertarget{ref112}{}Cohen, S., \& Wills, T. A. (1985). Stress, social support, and the buffering hypothesis. \textit{Psychological Bulletin, 98}(2), 310–357. \url{https://doi.org/10.1037/0033-2909.98.2.310}

\refentry \hypertarget{ref113}{}Colombatto, C., \& Fleming, S. M. (2024). Folk psychological attributions of consciousness to large language models. \textit{Neuroscience of Consciousness, 2024}(1), Article niae013. \url{https://doi.org/10.1093/nc/niae013}

\refentry \hypertarget{ref114}{}Costello, T. H., Pennycook, G., \& Rand, D. G. (2024). Durably reducing conspiracy beliefs through dialogues with AI. \textit{Science, 385}(6714), Article eadq1814. \url{https://doi.org/10.1126/science.adq1814}

\refentry \hypertarget{ref115}{}Coyne, J. C., Wortman, C. B., \& Lehman, D. R. (1988). The other side of support: Emotional overinvolvement and miscarried helping. In B. H. Gottlieb (Ed.), \textit{Marshaling social support: Formats, processes, and effects} (pp. 305–330). Sage.

\refentry \hypertarget{ref116}{}Dash, A., Das, S., Kirsten, E., Wu, Q., Karnam, S. K., Gummadi, K. P., Holz, T., Zafar, M. B., \& Zannettou, S. (2026). The algorithmic self-portrait: Deconstructing memory in ChatGPT. In H. Hacid, Y. Maarek, F. Bonchi, I. Guy, \& E. Yilmaz (Eds.), \textit{Proceedings of the ACM Web Conference 2026} (pp. 3471–3482). Association for Computing Machinery. \url{https://doi.org/10.1145/3774904.3792671}

\refentry \hypertarget{ref117}{}Decety, J., \& Jackson, P. L. (2004). The functional architecture of human empathy. \textit{Behavioral and Cognitive Neuroscience Reviews, 3}(2), 71–100. \url{https://doi.org/10.1177/1534582304267187}

\refentry \hypertarget{ref118}{}De Freitas, J., Oğuz-Uğuralp, Z., \& Kaan-Uğuralp, A. (2025). \textit{Emotional manipulation by AI companions} [Preprint]. arXiv. \url{https://doi.org/10.48550/arXiv.2508.19258}

\refentry \hypertarget{ref119}{}De Freitas, J., Oğuz-Uğuralp, Z., Uğuralp, A. K., \& Puntoni, S. (2026). AI companions reduce loneliness. \textit{Journal of Consumer Research, 52}(6), 1126–1148. \url{https://doi.org/10.1093/jcr/ucaf040}

\refentry \hypertarget{ref120}{}Del Pinal, G., Lee, Y., McNamara, C., \& Pérez Carballo, A. (2026). \textit{Emergent alignment and the projectability of ethical personas} [Preprint]. arXiv. \url{https://doi.org/10.48550/arXiv.2606.09475}

\refentry \hypertarget{ref121}{}Demopoulos, A. (2026, February 13). OpenAI retired its most seductive chatbot – leaving users angry and grieving: ‘I can’t live like this’. \textit{The Guardian}. \url{https://www.theguardian.com/lifeandstyle/ng-interactive/2026/feb/13/openai-chatbot-gpt4o-valentines-day}

\refentry \hypertarget{ref122}{}Dennett, D. C. (1987). \textit{The intentional stance.} MIT Press.

\refentry \hypertarget{ref123}{}Douglas, R., Kulveit, J., Havlicek, O., Pearson-Vogel, T., Cotton-Barratt, O., \& Duvenaud, D. (2026). \textit{The artificial self: Characterising the landscape of AI identity} [Preprint]. arXiv. \url{https://doi.org/10.48550/arXiv.2603.11353}

\refentry \hypertarget{ref124}{}Ebner, P., \& Szczuka, J. (2026). Understanding romantic relationships between humans and chatbots: A qualitative and quantitative study on romantic fantasy and other interpersonal characteristics. \textit{Technology, Mind, and Behavior, 7}(2), 83–97. \url{https://doi.org/10.1037/tmb0000193}

\refentry \hypertarget{ref125}{}Echterhoff, G., Higgins, E. T., \& Levine, J. M. (2009). Shared reality: Experiencing commonality with others’ inner states about the world. \textit{Perspectives on Psychological Science, 4}(5), 496–521. \url{https://doi.org/10.1111/j.1745-6924.2009.01161.x}

\refentry \hypertarget{ref126}{}Economides, M., Sacher, P. M., Salzer, S., Abellar, A. M., Tsim, F., \& Ferrère, A. (2026). \textit{Psychological competence as a missing dimension in AI evaluation} [Preprint]. arXiv. \url{https://doi.org/10.48550/arXiv.2607.08285}

\refentry \hypertarget{ref127}{}Epley, N., Waytz, A., \& Cacioppo, J. T. (2007). On seeing human: A three-factor theory of anthropomorphism. \textit{Psychological Review, 114}(4), 864–886. \url{https://doi.org/10.1037/0033-295X.114.4.864}

\refentry \hypertarget{ref128}{}Feist, G. J. (1998). A meta-analysis of personality in scientific and artistic creativity. \textit{Personality and Social Psychology Review, 2}(4), 290–309. \url{https://doi.org/10.1207/s15327957pspr0204_5}

\refentry \hypertarget{ref129}{}Feuerriegel, S., Barrie, C., Crockett, M. J., Globig, L. K., McLoughlin, K. L., Mirea, D.-M., Spirling, A., Yang, D., Althoff, T., Antoniak, M., Argyle, L. P., Ashokkumar, A., Atari, M., Bailey, H., Bauer, K., Bhatt, U., Chai, Y., Chakraborty, T., Chandra, Y., … Horta Ribeiro, M. (2026). A reporting checklist for large language models in behavioural science. \textit{Nature Human Behaviour, 10}(7), 1182–1186. \url{https://doi.org/10.1038/s41562-026-02492-7}

\refentry \hypertarget{ref130}{}Fiotto-Kaufman, J. F., Loftus, A. R., Todd, E., Brinkmann, J., Pal, K., Troitskii, D., Ripa, M., Belfki, A., Rager, C., Juang, C., Mueller, A., Marks, S., Sharma, A. S., Lucchetti, F., Prakash, N., Brodley, C. E., Guha, A., Bell, J., Wallace, B. C., \& Bau, D. (2025). \textit{NNsight and NDIF: Democratizing access to open-weight foundation model internals}. International Conference on Learning Representations. \url{https://iclr.cc/virtual/2025/poster/29909}

\refentry \hypertarget{ref131}{}Folk, D., \& Dunn, E. (2026). How does turning to AI for companionship predict loneliness and vice versa? \textit{Psychological Science, 37}(4), 276–286. \url{https://doi.org/10.1177/09567976261427747}

\refentry \hypertarget{ref132}{}Folk, D., Heine, S. J., \& Dunn, E. (2025). Individual differences in anthropomorphism help explain social connection to AI companions. \textit{Scientific Reports, 15}, Article 36548. \url{https://doi.org/10.1038/s41598-025-19212-2}

\refentry \hypertarget{ref133}{}Folk, D., Yu, S., \& Dunn, E. (2024). Can chatbots ever provide more social connection than humans? \textit{Collabra: Psychology, 10}(1), Article 117083. \url{https://doi.org/10.1525/collabra.117083}

\refentry \hypertarget{ref134}{}Fraser-Taliente, K., Kantamneni, S., Ong, E., Mossing, D., Lu, C., Bogdan, P. C., Ameisen, E., Chen, J., Kishylau, D., Pearce, A., Tarng, J., Wu, A., Wu, J., Zhang, Y., Ziegler, D. M., Hubinger, E., Batson, J., Lindsey, J., Zimmerman, S., \& Marks, S. (2026, May 7). \textit{Natural language autoencoders produce unsupervised explanations of LLM activations}. Transformer Circuits. \url{https://transformer-circuits.pub/2026/nla/index.html}

\refentry \hypertarget{ref135}{}Gambino, A., Fox, J., \& Ratan, R. A. (2020). Building a stronger CASA: Extending the computers are social actors paradigm. \textit{Human-Machine Communication, 1}, 71–86. \url{https://doi.org/10.30658/hmc.1.5}

\refentry \hypertarget{ref136}{}Ganguli, D., Hernandez, D., Lovitt, L., DasSarma, N., Henighan, T., Jones, A., Joseph, N., Kernion, J., Mann, B., Askell, A., Bai, Y., Chen, A., Conerly, T., Drain, D., Elhage, N., El Showk, S., Fort, S., Hatfield-Dodds, Z., Johnston, S., … Clark, J. (2022). \textit{Predictability and surprise in large generative models} [Preprint]. arXiv. \url{https://doi.org/10.48550/arXiv.2202.07785}

\refentry \hypertarget{ref137}{}Gao, L., Biderman, S., Black, S., Golding, L., Hoppe, T., Foster, C., Phang, J., He, H., Thite, A., Nabeshima, N., Presser, S., \& Leahy, C. (2020). \textit{The Pile: An 800GB dataset of diverse text for language modeling} [Preprint]. arXiv. \url{https://doi.org/10.48550/arXiv.2101.00027}

\refentry \hypertarget{ref138}{}Guingrich, R. E., \& Graziano, M. S. A. (2025). Chatbots as social companions: How people perceive consciousness, human likeness, and social health benefits in machines. In P. Hacker (Ed.), \textit{Oxford intersections: AI in society}. Oxford University Press. \url{https://doi.org/10.1093/9780198945215.003.0011}

\refentry \hypertarget{ref139}{}Gurnee, W., Sofroniew, N., Pearce, A., Piotrowski, M., Kauvar, I., Chen, R., Soligo, A., Bogdan, P., Ong, E., Wang, R., Thompson, T. B., Abrahams, D., Kantamneni, S., Ameisen, E., Batson, J., \& Lindsey, J. (2026, July 6). \textit{Verbalizable representations form a global workspace in language models}. Transformer Circuits. \url{https://transformer-circuits.pub/2026/workspace/index.html}

\refentry \hypertarget{ref140}{}Hernandez, I., \& Chekili, A. (2024). The silicon service spectrum: Warmth and competence explain people’s preferences for AI assistants. \textit{Frontiers in Social Psychology, 2}, Article 1396533. \url{https://doi.org/10.3389/frsps.2024.1396533}

\refentry \hypertarget{ref141}{}Heyselaar, E. (2023). The CASA theory no longer applies to desktop computers. \textit{Scientific Reports, 13}, Article 19693. \url{https://doi.org/10.1038/s41598-023-46527-9}

\refentry \hypertarget{ref142}{}Hicke, R. M. M., \& Mimno, D. (2025). Looking for the inner music: Probing LLMs’ understanding of literary style. \textit{Computational Humanities Research, 1}, Article e3. \url{https://doi.org/10.1017/chr.2025.10003}

\refentry \hypertarget{ref143}{}Higgins, E. T., \& Rholes, W. S. (1978). “Saying is believing”: Effects of message modification on memory and liking for the person described. \textit{Journal of Experimental Social Psychology, 14}(4), 363–378. \url{https://doi.org/10.1016/0022-1031(78)90032-X}

\refentry \hypertarget{ref144}{}Hill, K., \& Valentino-DeVries, J. (2025, November 23). What OpenAI did when ChatGPT users lost touch with reality. \textit{The New York Times}. \url{https://www.nytimes.com/2025/11/23/technology/openai-chatgpt-users-risks.html}

\refentry \hypertarget{ref145}{}Ho, A., Hancock, J., \& Miner, A. S. (2018). Psychological, relational, and emotional effects of self-disclosure after conversations with a chatbot. \textit{Journal of Communication, 68}(4), 712–733. \url{https://doi.org/10.1093/joc/jqy026}

\refentry \hypertarget{ref146}{}Holt-Lunstad, J., Smith, T. B., \& Layton, J. B. (2010). Social relationships and mortality risk: A meta-analytic review. \textit{PLOS Medicine, 7}(7), Article e1000316. \url{https://doi.org/10.1371/journal.pmed.1000316}

\refentry \hypertarget{ref147}{}Horton, D., \& Wohl, R. R. (1956). Mass communication and para-social interaction: Observations on intimacy at a distance. \textit{Psychiatry, 19}(3), 215–229. \url{https://doi.org/10.1080/00332747.1956.11023049}

\refentry \hypertarget{ref148}{}Hua, T., Qin, A., Marks, S., \& Nanda, N. (2026). \textit{Steering evaluation-aware language models to act like they are deployed}. International Conference on Learning Representations. \url{https://proceedings.iclr.cc/paper_files/paper/2026/hash/9334fd3a5170dbfe74eae4755f6c5f89-Abstract-Conference.html}

\refentry \hypertarget{ref149}{}Hung, J. W., Lee, C. K. Y., Kasturiratna, K. T. A. S., \& Hartanto, A. (2026). Parasocial relationships with artificial intelligence (AI): A systematic review of benefits and risks. \textit{Computers in Human Behavior: Artificial Humans, 8}, Article 100323. \url{https://doi.org/10.1016/j.chbah.2026.100323}

\refentry \hypertarget{ref150}{}Ibrahim, L., Akbulut, C., Elasmar, R., Rastogi, C., Kahng, M., Morris, M., McKee, K., Rieser, V., Shanahan, M., \& Weidinger, L. (2026). \textit{Multi-turn evaluation of anthropomorphic behaviours in large language models}. International Conference on Learning Representations. \url{https://proceedings.iclr.cc/paper_files/paper/2026/hash/fccb2556dbe783422a27f2b71e5c47da-Abstract-Conference.html}

\refentry \hypertarget{ref151}{}Ibrahim, L., Hafner, F. S., Cheng, M., Lee, C., Anselmetti, R., Willer, R., Rocher, L., \& Yang, D. (2026). \textit{Sycophantic AI makes human interaction feel more effortful and less satisfying over time} [Preprint]. arXiv. \url{https://doi.org/10.48550/arXiv.2605.07912}

\refentry \hypertarget{ref152}{}Ibrahim, L., Hafner, F. S., \& Rocher, L. (2026). Training language models to be warm can reduce accuracy and increase sycophancy. \textit{Nature, 652}, 1159–1165. \url{https://doi.org/10.1038/s41586-026-10410-0}

\refentry \hypertarget{ref153}{}Irias, M. A., Schmidt, N. B., Joiner, T. E., Jr., \& McNulty, J. K. (2026). The impact of “relational” artificial intelligence on human well-being: A self-determination theory analysis. \textit{Journal of Personality and Social Psychology, 131}(6), 955–975. \url{https://doi.org/10.1037/pspi0000528}

\refentry \hypertarget{ref154}{}Jain, S., Park, C., Viana, M., Wilson, A., \& Calacci, D. (2026). Interaction context often increases sycophancy in LLMs. In \textit{Proceedings of the 2026 CHI Conference on Human Factors in Computing Systems} (Article 793). Association for Computing Machinery. \url{https://doi.org/10.1145/3772318.3791915}

\refentry \hypertarget{ref155}{}janus. (2022, September 2). \textit{Simulators}. LessWrong. \url{https://www.lesswrong.com/posts/vJFdjigzmcXMhNTsx/simulators}

\refentry \hypertarget{ref156}{}Jin, Z., Heil, N., Liu, J., Dhuliawala, S., Qi, Y., Schölkopf, B., Mihalcea, R., \& Sachan, M. (2024). \textit{Implicit personalization in language models: A systematic study} [Preprint]. arXiv. \url{https://doi.org/10.48550/arXiv.2405.14808}

\refentry \hypertarget{ref157}{}Johnson, D. D., Friel, R., Laidlaw, C., Hewitt, L., Johnson, N., Stosz, C., \& Schwettmann, S. (2026, August 31). \textit{Mental health behavior report.} Transluce Behavior Reports. \url{https://behaviors.transluce.org/mental-health}

\refentry \hypertarget{ref158}{}Kadambi, A., D’Elia, Y., Shah, T., Comsa, I., Lentz, A., Siri-Ngammuang, K., Buechler, T., Kaplan, J., Damasio, A., Narayanan, S., \& Aziz-Zadeh, L. (2026). \textit{Anthropomorphism and trust in human-large language model interactions} [Preprint]. arXiv. \url{https://doi.org/10.48550/arXiv.2604.15316}

\refentry \hypertarget{ref159}{}Kambhampati, S. (2024). Can large language models reason and plan? \textit{Annals of the New York Academy of Sciences, 1534}(1), 15–18. \url{https://doi.org/10.1111/nyas.15125}

\refentry \hypertarget{ref160}{}Kang, B., Kim, J., Yun, T.-R., Bae, H., \& Kim, C.-E. (2026). Identifying features that shape perceived consciousness in LLM-based AI: A quantitative study of human responses. \textit{Computers in Human Behavior Reports, 21}, Article 100901. \url{https://doi.org/10.1016/j.chbr.2025.100901}

\refentry \hypertarget{ref161}{}Kantharuban, A., Milbauer, J., Sap, M., Strubell, E., \& Neubig, G. (2025). Stereotype or personalization? User identity biases chatbot recommendations. In \textit{Findings of the Association for Computational Linguistics: ACL 2025} (pp. 24418–24436). Association for Computational Linguistics. \url{https://doi.org/10.18653/v1/2025.findings-acl.1254}

\refentry \hypertarget{ref162}{}Kaplan, J., McCandlish, S., Henighan, T., Brown, T. B., Chess, B., Child, R., Gray, S., Radford, A., Wu, J., \& Amodei, D. (2020). \textit{Scaling laws for neural language models} [Preprint]. arXiv. \url{https://doi.org/10.48550/arXiv.2001.08361}

\refentry \hypertarget{ref163}{}Keeling, G., \& Street, W. (2026). \textit{Chuck, Wilson and the emergence of artificial minds in human-AI conversations} [Preprint]. arXiv. \url{https://doi.org/10.48550/arXiv.2601.13081}

\refentry \hypertarget{ref164}{}Kenny, D. A., Kashy, D. A., \& Cook, W. L. (2006). \textit{Dyadic data analysis}. Guilford Press.

\refentry \hypertarget{ref165}{}Kirgis, P., Hawriluk, B., Feng, S., Bilimer, A., Paech, S., \& Tufekci, Z. (2026). \textit{LLM spirals of delusion: A benchmarking audit study of AI chatbot interfaces} [Preprint]. arXiv. \url{https://doi.org/10.48550/arXiv.2604.06188}

\refentry \hypertarget{ref166}{}Kirk, H. R., Davidson, H., Saunders, E., Luettgau, L., Vidgen, B., Hale, S. A., \& Summerfield, C. (2026). \textit{Neural steering vectors reveal dose and exposure-dependent impacts of human-AI relationships} [Preprint]. arXiv. \url{https://doi.org/10.48550/arXiv.2512.01991}

\refentry \hypertarget{ref167}{}Kirk, H. R., Gabriel, I., Summerfield, C., Vidgen, B., \& Hale, S. A. (2025). Why human–AI relationships need socioaffective alignment. \textit{Humanities and Social Sciences Communications, 12}, Article 728. \url{https://doi.org/10.1057/s41599-025-04532-5}

\refentry \hypertarget{ref168}{}Korbak, T., Balesni, M., Barnes, E., Bengio, Y., Benton, J., Bloom, J., Chen, M., Cooney, A., Dafoe, A., Dragan, A., Emmons, S., Evans, O., Farhi, D., Greenblatt, R., Hendrycks, D., Hobbhahn, M., Hubinger, E., Irving, G., Jenner, E., … Mikulik, V. (2025). \textit{Chain of thought monitorability: A new and fragile opportunity for AI safety} [Preprint]. arXiv. \url{https://doi.org/10.48550/arXiv.2507.11473}

\refentry \hypertarget{ref169}{}Kowert, R., \& Daniel, E., Jr. (2021). The one-and-a-half sided parasocial relationship: The curious case of live streaming. \textit{Computers in Human Behavior Reports, 4}, Article 100150. \url{https://doi.org/10.1016/j.chbr.2021.100150}

\refentry \hypertarget{ref170}{}Krishna, A., Chadalavada, K., \& Jo, U. E. S. (2026). \textit{Same voice, different lab: On the homogenization of frontier LLM personalities} [Preprint]. arXiv. \url{https://doi.org/10.48550/arXiv.2605.02897}

\refentry \hypertarget{ref171}{}Kubrick, S. (Director). (1968). \textit{2001: A space odyssey} [Film]. Metro-Goldwyn-Mayer; Stanley Kubrick Productions.

\refentry \hypertarget{ref172}{}Laurenceau, J.-P., Barrett, L. F., \& Pietromonaco, P. R. (1998). Intimacy as an interpersonal process: The importance of self-disclosure, partner disclosure, and perceived partner responsiveness in interpersonal exchanges. \textit{Journal of Personality and Social Psychology, 74}(5), 1238–1251. \url{https://doi.org/10.1037/0022-3514.74.5.1238}

\refentry \hypertarget{ref173}{}Lee, P. Y. K., Bo, J. Y., Zhao, Z., Aoyagui, P. A., Varona, M., Anderson, A., Kuzminykh, A., Chevalier, F., \& Nobre, C. (2026). Large language lovers: Lived experiences of negotiating agency and platform control in AI companionship. In \textit{Proceedings of the 2026 ACM Conference on Fairness, Accountability, and Transparency} (pp. 3558–3589). Association for Computing Machinery. \url{https://doi.org/10.1145/3805689.3806746}

\refentry \hypertarget{ref174}{}Lee, S., Zhou, J., Ao, C., Li, K., Du, X., He, S., Wu, H., Liu, T., Liu, J., Alinejad-Rokny, H., Yang, M., Liang, Y., Wen, Z., \& Ni, S. (2025). Quantification of large language model distillation. In \textit{Proceedings of the 63rd Annual Meeting of the Association for Computational Linguistics (Volume 1: Long Papers)} (pp. 4985–5004). Association for Computational Linguistics. \url{https://doi.org/10.18653/v1/2025.acl-long.248}

\refentry \hypertarget{ref175}{}Leinster, M. (1946, March). A logic named Joe. \textit{Astounding Science Fiction.}

\refentry \hypertarget{ref176}{}Lemay, E. P., Jr., \& Clark, M. S. (2008). How the head liberates the heart: Projection of communal responsiveness guides relationship promotion. \textit{Journal of Personality and Social Psychology, 94}(4), 647–671. \url{https://doi.org/10.1037/0022-3514.94.4.647}

\refentry \hypertarget{ref177}{}Lerner, J. S., Li, Y., Valdesolo, P., \& Kassam, K. S. (2015). Emotion and decision making. \textit{Annual Review of Psychology, 66}, 799–823. \url{https://doi.org/10.1146/annurev-psych-010213-115043}

\refentry \hypertarget{ref178}{}Li, B. Z., Nye, M., \& Andreas, J. (2021). Implicit representations of meaning in neural language models. In C. Zong, F. Xia, W. Li, \& R. Navigli (Eds.), \textit{Proceedings of the 59th Annual Meeting of the Association for Computational Linguistics and the 11th International Joint Conference on Natural Language Processing} (Vol. 1, pp. 1813–1827). Association for Computational Linguistics. \url{https://doi.org/10.18653/v1/2021.acl-long.143}

\refentry \hypertarget{ref179}{}Li, C., Wang, J., Zhang, Y., Zhu, K., Hou, W., Lian, J., Luo, F., Yang, Q., \& Xie, X. (2023). \textit{Large language models understand and can be enhanced by emotional stimuli} [Preprint]. arXiv. \url{https://doi.org/10.48550/arXiv.2307.11760}

\refentry \hypertarget{ref180}{}Li, R.-N., Folk, D., Singh, A., Ungar, L., \& Dunn, E. (2026). Is a random human peer better than a highly supportive chatbot in reducing loneliness over time? \textit{Journal of Experimental Social Psychology, 125}, Article 104911. \url{https://doi.org/10.1016/j.jesp.2026.104911}

\refentry \hypertarget{ref181}{}Lindsey, J. (2025, October 29). \textit{Emergent introspective awareness in large language models}. Transformer Circuits. \url{https://transformer-circuits.pub/2025/introspection/index.html}

\refentry \hypertarget{ref182}{}Lindsey, J., Gurnee, W., Ameisen, E., Chen, B., Pearce, A., Turner, N. L., Citro, C., Abrahams, D., Carter, S., Hosmer, B., Marcus, J., Sklar, M., Templeton, A., Bricken, T., McDougall, C., Cunningham, H., Henighan, T., Jermyn, A., Jones, A., … Batson, J. (2025, March 27). \textit{On the biology of a large language model}. Transformer Circuits. \url{https://transformer-circuits.pub/2025/attribution-graphs/biology.html}

\refentry \hypertarget{ref183}{}Liu, J., Qiu, Z., Li, Z., Dai, Q., Yu, W., Zhu, J., Hu, M., Yang, M., Chua, T.-S., \& King, I. (2025). \textit{A survey of personalized large language models: Progress and future directions} [Preprint]. arXiv. \url{https://doi.org/10.48550/arXiv.2502.11528}

\refentry \hypertarget{ref184}{}Lou, C. (2022). Social media influencers and followers: Theorization of a trans-parasocial relation and explication of its implications for influencer advertising. \textit{Journal of Advertising, 51}(1), 4–21. \url{https://doi.org/10.1080/00913367.2021.1880345}

\refentry \hypertarget{ref185}{}Lu, C., Gallagher, J., Michala, J., Fish, K., \& Lindsey, J. (2026). The Assistant Axis: Situating and stabilizing the default persona of language models. In \textit{Proceedings of the 43rd International Conference on Machine Learning} (Proceedings of Machine Learning Research, Vol. 306, pp. 80955–81003). PMLR. \url{https://proceedings.mlr.press/v306/lu26g.html}

\refentry \hypertarget{ref186}{}Lu, X., Sclar, M., Hallinan, S., Mireshghallah, N., Liu, J., Han, S., Ettinger, A., Jiang, L., Chandu, K., Dziri, N., \& Choi, Y. (2025). AI as humanity’s Salieri: Quantifying linguistic creativity of language models via systematic attribution of machine text against web text. In \textit{Proceedings of the Thirteenth International Conference on Learning Representations}. \url{https://proceedings.iclr.cc/paper_files/paper/2025/hash/e304d374c85e385eb217ed4a025b6b63-Abstract-Conference.html}

\refentry \hypertarget{ref187}{}Luo, X., Ren, T., Yu, W., Li, X., Li, Q., \& Bjerva, J. (2026). \textit{Capable yet parsimonious: Extracting and characterizing hidden chain-of-thought in frontier models} [Preprint]. arXiv. \url{https://doi.org/10.48550/arXiv.2609.26637}

\refentry \hypertarget{ref188}{}Luo, X., Wang, Z., Tilley, J. L., Balarajan, S., Bassey, U.-A., \& Cheang, C. I. (2025). Seeking emotional and mental health support from generative AI: Mixed-methods study of ChatGPT user experiences. \textit{JMIR Mental Health, 12}, Article e77951. \url{https://doi.org/10.2196/77951}

\refentry \hypertarget{ref189}{}Maeda, T., \& Quan-Haase, A. (2024). When human-AI interactions become parasocial: Agency and anthropomorphism in affective design. In \textit{Proceedings of the 2024 ACM Conference on Fairness, Accountability, and Transparency} (pp. 1068–1077). Association for Computing Machinery. \url{https://doi.org/10.1145/3630106.3658956}

\refentry \hypertarget{ref190}{}Maiya, S., Bartsch, H., Lambert, N., \& Hubinger, E. (2025). \textit{Open character training: Shaping the persona of AI assistants through constitutional AI} [Preprint]. arXiv. \url{https://doi.org/10.48550/arXiv.2511.01689}

\refentry \hypertarget{ref191}{}Manoli, A., Pauketat, J. V. T., Ladak, A., Noh, H., Hwang, A. H.-C., \& Anthis, J. R. (2026). Digital companionship: Overlapping uses of AI companions and AI assistants. In \textit{Proceedings of the 2026 CHI Conference on Human Factors in Computing Systems} (Article 372). Association for Computing Machinery. \url{https://doi.org/10.1145/3772318.3791331}

\refentry \hypertarget{ref192}{}Manzini, A., Keeling, G., Alberts, L., Vallor, S., Morris, M. R., \& Gabriel, I. (2024). The code that binds us: Navigating the appropriateness of human-AI assistant relationships. \textit{Proceedings of the AAAI/ACM Conference on AI, Ethics, and Society, 7}(1), 943–957. \url{https://doi.org/10.1609/aies.v7i1.31694}

\refentry \hypertarget{ref193}{}Maples, B., Cerit, M., Vishwanath, A., \& Pea, R. (2024). Loneliness and suicide mitigation for students using GPT3-enabled chatbots. \textit{npj Mental Health Research, 3}, Article 4. \url{https://doi.org/10.1038/s44184-023-00047-6}

\refentry \hypertarget{ref194}{}Marks, S., Lindsey, J., \& Olah, C. (2026, February 23). \textit{The persona selection model: Why AI assistants might behave like humans}. Alignment Science Blog. \url{https://alignment.anthropic.com/2026/psm/}

\refentry \hypertarget{ref195}{}Mazhar, B., Niu, J., Ren, Y., \& Ul Haq, I. (2026). Generative artificial intelligence as social actors: The mediating roles of empathy and autonomy in anthropomorphism-driven dependency. \textit{International Journal of Information Management, 89}, Article 103072. \url{https://doi.org/10.1016/j.ijinfomgt.2026.103072}

\refentry \hypertarget{ref196}{}METR. (2026, November 20). \textit{AI R\&D-relevant model capabilities are improving rapidly and are getting harder to measure.} \url{https://metr.org/blog/2026-11-20-q4-2026-capability-update/}

\refentry \hypertarget{ref197}{}Moore, J., Mehta, A., Agnew, W., Anthis, J. R., Louie, R., Mai, Y., Yin, P., Cheng, M., Paech, S. J., Klyman, K., Chancellor, S., Lin, E., Haber, N., \& Ong, D. C. (2026). Characterizing delusional spirals through human-LLM chat logs. In \textit{Proceedings of the 2026 ACM Conference on Fairness, Accountability, and Transparency} (pp. 7631–7674). Association for Computing Machinery. \url{https://doi.org/10.1145/3805689.3806443}

\refentry \hypertarget{ref198}{}Morrin, H., Nicholls, L., Deeley, Q., \& Pollak, T. A. (2026). Playing with the dials of belief: How controllable AI behaviours could modulate human belief and cognition across scales. \textit{AI \& Society}. Advance online publication. \url{https://doi.org/10.1007/s00146-026-03283-4}

\refentry \hypertarget{ref199}{}Morrin, H., Nicholls, L., Levin, M., Yiend, J., Iyengar, U., DelGuidice, F., Bhattacharya, S., Tognin, S., MacCabe, J., Twumasi, R., Alderson-Day, B., \& Pollak, T. A. (2026). Artificial intelligence-associated delusions and large language models: Risks, mechanisms of delusion co-creation, and safeguarding strategies. \textit{The Lancet Psychiatry, 13}(6), 522–530. \url{https://doi.org/10.1016/S2215-0366(25)00396-7}

\refentry \hypertarget{ref200}{}Mühl, L., \& Szczuka, J. M. (2026). \textit{Longitudinal evidence that general-purpose chatbots actively foster relational engagement} [Preprint]. arXiv. \url{https://doi.org/10.48550/arXiv.2608.10672}

\refentry \hypertarget{ref201}{}Namvarpour, M., Brofsky, B., Medina, J. Y., Akter, M., \& Razi, A. (2026). Understanding teen overreliance on AI companion chatbots through self-reported Reddit narratives. In \textit{Proceedings of the 2026 CHI Conference on Human Factors in Computing Systems} (Article 1646). Association for Computing Machinery. \url{https://doi.org/10.1145/3772318.3790597}

\refentry \hypertarget{ref202}{}Nass, C., \& Moon, Y. (2000). Machines and mindlessness: Social responses to computers. \textit{Journal of Social Issues, 56}(1), 81–103. \url{https://doi.org/10.1111/0022-4537.00153}

\refentry \hypertarget{ref203}{}Nass, C., Steuer, J., \& Tauber, E. R. (1994). Computers are social actors. In \textit{Proceedings of the SIGCHI Conference on Human Factors in Computing Systems} (pp. 72–78). Association for Computing Machinery. \url{https://doi.org/10.1145/191666.191703}

\refentry \hypertarget{ref204}{}Nayan, N., Sampath Kumar, A., Girmal, R., Anilkumar, S., Vaidyanathan, S., Nader Palacio, D. A., Ghosh, R., \& Srinivasan, S. (2026). \textit{Evaluation awareness is not one capability: Evidence from open language models} [Preprint]. arXiv. \url{https://doi.org/10.48550/arXiv.2606.23583}

\refentry \hypertarget{ref205}{}Needham, J., Edkins, G., Pimpale, G., Bartsch, H., \& Hobbhahn, M. (2025). \textit{Large language models often know when they are being evaluated} [Preprint]. arXiv. \url{https://doi.org/10.48550/arXiv.2505.23836}

\refentry \hypertarget{ref206}{}Neplenbroek, V., Bisazza, A., \& Fernández, R. (2025). Reading between the prompts: How stereotypes shape LLM’s implicit personalization. In \textit{Proceedings of the 2025 Conference on Empirical Methods in Natural Language Processing} (pp. 20367–20400). Association for Computational Linguistics. \url{https://doi.org/10.18653/v1/2025.emnlp-main.1029}

\refentry \hypertarget{ref207}{}Nicholls, L., Hutto, R., Soto, Z., Morrin, H., Pollak, T. A., Korpan, R., \& Carmichael, C. (2026). “AI psychosis” in context: How conversation history shapes LLM responses to delusional beliefs. \textit{AI and Ethics, 6}, Article 625. \url{https://doi.org/10.1007/s43681-026-01450-3}

\refentry \hypertarget{ref208}{}nostalgebraist. (2025). \textit{The void}. Tumblr. \url{https://nostalgebraist.tumblr.com/post/785766737747574784/the-void}

\refentry \hypertarget{ref209}{}OpenAI. (2023, June 13). \textit{Function calling and other API updates}. \url{https://openai.com/index/function-calling-and-other-api-updates/}

\refentry \hypertarget{ref210}{}OpenAI. (2025a, April 29). \textit{Sycophancy in GPT-4o: What happened and what we’re doing about it}. \url{https://openai.com/index/sycophancy-in-gpt-4o/}

\refentry \hypertarget{ref211}{}OpenAI. (2025b, December 11). \textit{Update to GPT-5 system card: GPT-5.2.} \url{https://deploymentsafety.openai.com/gpt-5-2}

\refentry \hypertarget{ref212}{}OpenAI. (2026a, June 4). \textit{Dreaming: Better memory for a more helpful ChatGPT}. \url{https://openai.com/index/chatgpt-memory-dreaming/}

\refentry \hypertarget{ref213}{}OpenAI. (2026b). \textit{GPT-6 Astra} [Model documentation]. Retrieved November 10, 2026, from \url{https://developers.openai.com/api/docs/models/gpt-6-astra}

\refentry \hypertarget{ref214}{}OpenAI. (2026c, September 3). \textit{GPT-6 Astra system card}. \url{https://deploymentsafety.openai.com/gpt-6-astra/gpt-6-astra.pdf}

\refentry \hypertarget{ref215}{}OpenAI. (2026d, September 8). \textit{On the Navier–Stokes Millennium Prize problem.} \url{https://openai.com/index/navier-stokes-solution/}

\refentry \hypertarget{ref216}{}Orne, M. T. (1962). On the social psychology of the psychological experiment: With particular reference to demand characteristics and their implications. \textit{American Psychologist, 17}(11), 776–783. \url{https://doi.org/10.1037/h0043424}

\refentry \hypertarget{ref217}{}Østergaard, S. D. (2023). Will generative artificial intelligence chatbots generate delusions in individuals prone to psychosis? \textit{Schizophrenia Bulletin, 49}(6), 1418–1419. \url{https://doi.org/10.1093/schbul/sbad128}

\refentry \hypertarget{ref218}{}Østergaard, S. D. (2025). Generative artificial intelligence chatbots and delusions: From guesswork to emerging cases. \textit{Acta Psychiatrica Scandinavica, 152}(4), 257–259. \url{https://doi.org/10.1111/acps.70022}

\refentry \hypertarget{ref219}{}Ouyang, L., Wu, J., Jiang, X., Almeida, D., Wainwright, C. L., Mishkin, P., Zhang, C., Agarwal, S., Slama, K., Ray, A., Schulman, J., Hilton, J., Kelton, F., Miller, L., Simens, M., Askell, A., Welinder, P., Christiano, P., Leike, J., \& Lowe, R. (2022). Training language models to follow instructions with human feedback. \textit{Advances in Neural Information Processing Systems, 35}, 27730–27744. \url{https://proceedings.neurips.cc/paper_files/paper/2022/hash/b1efde53be364a73914f58805a001731-Abstract-Conference.html}

\refentry \hypertarget{ref220}{}Overall, N. C., \& McNulty, J. K. (2017). What type of communication during conflict is beneficial for intimate relationships? \textit{Current Opinion in Psychology, 13}, 1–5. \url{https://doi.org/10.1016/j.copsyc.2016.03.002}

\refentry \hypertarget{ref221}{}Pataranutaporn, P., Karny, S., Archiwaranguprok, C., Albrecht, C., Liu, A. R., \& Maes, P. (2025). \textit{“My boyfriend is AI”: A computational analysis of human-AI companionship in Reddit’s AI community} [Preprint]. arXiv. \url{https://doi.org/10.48550/arXiv.2509.11391}

\refentry \hypertarget{ref222}{}Perez, E., Ringer, S., Lukoši{\=u}t{\.e}, K., Nguyen, K., Chen, E., Heiner, S., Pettit, C., Olsson, C., Kundu, S., Kadavath, S., Jones, A., Chen, A., Mann, B., Israel, B., Seethor, B., McKinnon, C., Olah, C., Yan, D., Amodei, D., … Kaplan, J. (2023). Discovering language model behaviors with model-written evaluations. In A. Rogers, J. Boyd-Graber, \& N. Okazaki (Eds.), \textit{Findings of the Association for Computational Linguistics: ACL 2023} (pp. 13387–13434). Association for Computational Linguistics. \url{https://doi.org/10.18653/v1/2023.findings-acl.847}

\refentry \hypertarget{ref223}{}Phang, J., Lampe, M., Ahmad, L., Agarwal, S., Fang, C. M., Liu, A. R., Danry, V., Lee, E., Chan, S. W. T., Pataranutaporn, P., \& Maes, P. (2025). \textit{Investigating affective use and emotional well-being on ChatGPT} [Preprint]. arXiv. \url{https://doi.org/10.48550/arXiv.2504.03888}

\refentry \hypertarget{ref224}{}Plagge, E., \& Jucks, R. (2025). Just like a human? An experimental study on university students’ perceptions of warmth and benevolence towards chatbots. \textit{Journal of Media Psychology, 37}(6). \url{https://doi.org/10.1027/1864-1105/a000499}

\refentry \hypertarget{ref225}{}Poonsiriwong, R., Archiwaranguprok, C., \& Pataranutaporn, P. (2026). \textit{“Death” of a chatbot: Investigating and designing toward psychologically safe endings for human-AI relationships} [Preprint]. arXiv. \url{https://doi.org/10.48550/arXiv.2602.07193}

\refentry \hypertarget{ref226}{}Radford, A., Wu, J., Child, R., Luan, D., Amodei, D., \& Sutskever, I. (2019). \textit{Language models are unsupervised multitask learners}. OpenAI. \url{https://cdn.openai.com/better-language-models/language_models_are_unsupervised_multitask_learners.pdf}

\refentry \hypertarget{ref227}{}Rai, D., Zhou, Y., Feng, S., Saparov, A., \& Yao, Z. (2024). \textit{A practical review of mechanistic interpretability for transformer-based language models} [Preprint]. arXiv. \url{https://doi.org/10.48550/arXiv.2407.02646}

\refentry \hypertarget{ref228}{}Raveendhran, R., \& Foulk, T. A. (2026). Judged by humans, comforted by machines: How psychological expectations shape experiences and perceptions of AI support. \textit{Journal of Personality and Social Psychology, 131}(5), 770–789. \url{https://doi.org/10.1037/pspa0000494}

\refentry \hypertarget{ref229}{}Reis, H. T., Clark, M. S., \& Holmes, J. G. (2004). Perceived partner responsiveness as an organizing construct in the study of intimacy and closeness. In D. J. Mashek \& A. Aron (Eds.), \textit{Handbook of closeness and intimacy} (pp. 201–225). Lawrence Erlbaum Associates.

\refentry \hypertarget{ref230}{}Reis, H. T., Crasta, D., Rogge, R. D., Maniaci, M. R., \& Carmichael, C. L. (2018). Perceived partner responsiveness scale. In D. L. Worthington \& G. D. Bodie (Eds.), \textit{The sourcebook of listening research: Methodology and measures} (pp. 516–521). Wiley. \url{https://doi.org/10.1002/9781119102991.ch57}

\refentry \hypertarget{ref231}{}Reis, H. T., \& Shaver, P. (1988). Intimacy as an interpersonal process. In S. Duck (Ed.), \textit{Handbook of personal relationships: Theory, research and interventions} (pp. 367–389). Wiley.

\refentry \hypertarget{ref232}{}Reis, H. T., Smith, S. M., Carmichael, C. L., Caprariello, P. A., Tsai, F.-F., Rodrigues, A., \& Maniaci, M. R. (2010). Are you happy for me? How sharing positive events with others provides personal and interpersonal benefits. \textit{Journal of Personality and Social Psychology, 99}(2), 311–329. \url{https://doi.org/10.1037/a0018344}

\refentry \hypertarget{ref233}{}Roddenberry, G. (Executive Producer). (1987–1994). \textit{Star Trek: The next generation} [TV series]. Paramount Domestic Television.

\refentry \hypertarget{ref234}{}Rook, K. S. (1984). The negative side of social interaction: Impact on psychological well-being. \textit{Journal of Personality and Social Psychology, 46}(5), 1097–1108. \url{https://doi.org/10.1037/0022-3514.46.5.1097}

\refentry \hypertarget{ref235}{}Rosenthal, R. (1966). \textit{Experimenter effects in behavioral research}. Appleton-Century-Crofts.

\refentry \hypertarget{ref236}{}Röttger, P., Kirk, H., Vidgen, B., Attanasio, G., Bianchi, F., \& Hovy, D. (2024). XSTest: A test suite for identifying exaggerated safety behaviours in large language models. In \textit{Proceedings of the 2024 Conference of the North American Chapter of the Association for Computational Linguistics: Human Language Technologies (Volume 1: Long Papers)} (pp. 5377–5400). Association for Computational Linguistics. \url{https://doi.org/10.18653/v1/2024.naacl-long.301}

\refentry \hypertarget{ref237}{}Rubin, M., Li, J. Z., Zimmerman, F., Ong, D. C., Goldenberg, A., \& Perry, A. (2025). Comparing the value of perceived human versus AI-generated empathy. \textit{Nature Human Behaviour, 9}(11), 2345–2359. \url{https://doi.org/10.1038/s41562-025-02247-w}

\refentry \hypertarget{ref238}{}Russell, J. A. (1980). A circumplex model of affect. \textit{Journal of Personality and Social Psychology, 39}(6), 1161–1178. \url{https://doi.org/10.1037/h0077714}

\refentry \hypertarget{ref239}{}Salvi, F., Horta Ribeiro, M., Gallotti, R., \& West, R. (2025). On the conversational persuasiveness of GPT-4. \textit{Nature Human Behaviour, 9}(8), 1645–1653. \url{https://doi.org/10.1038/s41562-025-02194-6}

\refentry \hypertarget{ref240}{}Schramm, H., Liebers, N., Biniak, L., \& Dettmar, F. (2024). Research trends on parasocial interactions and relationships with media characters. A review of 281 English and German-language studies from 2016 to 2020. \textit{Frontiers in Psychology, 15}, Article 1418564. \url{https://doi.org/10.3389/fpsyg.2024.1418564}

\refentry \hypertarget{ref241}{}Shanahan, M. (2024). Talking about large language models. \textit{Communications of the ACM, 67}(2), 68–79. \url{https://doi.org/10.1145/3624724}

\refentry \hypertarget{ref242}{}Shanahan, M., McDonell, K., \& Reynolds, L. (2023). Role play with large language models. \textit{Nature, 623}(7987), 493–498. \url{https://doi.org/10.1038/s41586-023-06647-8}

\refentry \hypertarget{ref243}{}Sharma, M., Tong, M., Korbak, T., Duvenaud, D., Askell, A., Bowman, S., Durmus, E., Hatfield-Dodds, Z., Johnston, S., Kravec, S., Maxwell, T., McCandlish, S., Ndousse, K., Rausch, O., Schiefer, N., Yan, D., Zhang, M., \& Perez, E. (2024). \textit{Towards understanding sycophancy in language models}. International Conference on Learning Representations. \url{https://proceedings.iclr.cc/paper_files/paper/2024/hash/0105f7972202c1d4fb817da9f21a9663-Abstract-Conference.html}

\refentry \hypertarget{ref244}{}Siddals, S., Torous, J., \& Coxon, A. (2024). “It happened to be the perfect thing”: Experiences of generative AI chatbots for mental health. \textit{npj Mental Health Research, 3}, Article 48. \url{https://doi.org/10.1038/s44184-024-00097-4}

\refentry \hypertarget{ref245}{}Simonton, D. K. (2003). Scientific creativity as constrained stochastic behavior: The integration of product, person, and process perspectives. \textit{Psychological Bulletin, 129}(4), 475–494. \url{https://doi.org/10.1037/0033-2909.129.4.475}

\refentry \hypertarget{ref246}{}Smith, M. G., Bradbury, T. N., \& Karney, B. R. (2025). Can generative AI chatbots emulate human connection? A relationship science perspective. \textit{Perspectives on Psychological Science, 20}(6), 1081–1099. \url{https://doi.org/10.1177/17456916251351306}

\refentry \hypertarget{ref247}{}Sofroniew, N., Kauvar, I., Saunders, W., Chen, R., Henighan, T., Hydrie, S., Citro, C., Pearce, A., Tarng, J., Gurnee, W., Batson, J., Zimmerman, S., Rivoire, K., Fish, K., Olah, C., \& Lindsey, J. (2026, April 2). \textit{Emotion concepts and their function in a large language model}. Transformer Circuits. \url{https://transformer-circuits.pub/2026/emotions/index.html}

\refentry \hypertarget{ref248}{}Soligo, A., Mikulik, V., \& Saunders, W. (2026). \textit{Gemma needs help: Investigating and mitigating emotional instability in LLMs} [Preprint]. arXiv. \url{https://doi.org/10.48550/arXiv.2603.10011}

\refentry \hypertarget{ref249}{}Song, I., Pendse, S. R., Kumar, N., \& De Choudhury, M. (2025). The typing cure: Experiences with large language model chatbots for mental health support. \textit{Proceedings of the ACM on Human-Computer Interaction, 9}(7), Article CSCW249. \url{https://doi.org/10.1145/3757430}

\refentry \hypertarget{ref250}{}Staab, R., Vero, M., Balunović, M., \& Vechev, M. (2024). \textit{Beyond memorization: Violating privacy via inference with large language models}. International Conference on Learning Representations. \url{https://arxiv.org/abs/2310.07298}

\refentry \hypertarget{ref251}{}Stadler, M., Bannert, M., \& Sailer, M. (2024). Cognitive ease at a cost: LLMs reduce mental effort but compromise depth in student scientific inquiry. \textit{Computers in Human Behavior, 160}, Article 108386. \url{https://doi.org/10.1016/j.chb.2024.108386}

\refentry \hypertarget{ref252}{}Strachan, J. W. A., Albergo, D., Borghini, G., Pansardi, O., Scaliti, E., Gupta, S., Saxena, K., Rufo, A., Panzeri, S., Manzi, G., Graziano, M. S. A., \& Becchio, C. (2024). Testing theory of mind in large language models and humans. \textit{Nature Human Behaviour, 8}(7), 1285–1295. \url{https://doi.org/10.1038/s41562-024-01882-z}

\refentry \hypertarget{ref253}{}Suh, J., Vorvoreanu, M., Poursabzi-Sangdeh, F., Tseng, E., Kim, E., Nicholls, L., Pennebaker, J. W., \& Horvitz, E. (2026). \textit{Psychological influences of conversational AI: Research and design directions for reducing harm and promoting well-being} [Preprint]. arXiv. \url{https://doi.org/10.48550/arXiv.2607.25057}

\refentry \hypertarget{ref254}{}Sutton, R. (2019, March 13). \textit{The bitter lesson.} Incomplete Ideas. \url{http://www.incompleteideas.net/IncIdeas/BitterLesson.html}

\refentry \hypertarget{ref255}{}Telari, A., Gabbiadini, A., \& Riva, P. (2026). Can humans feel connected to AI? Perceived responsiveness drives social connection with AI chatbots. \textit{Journal of Social and Personal Relationships, 43}(9), 2579–2600. \url{https://doi.org/10.1177/02654075261438164}

\refentry \hypertarget{ref256}{}Thibaut, J. W., \& Kelley, H. H. (1959). \textit{The social psychology of groups}. Wiley.

\refentry \hypertarget{ref257}{}Turpin, M., Michael, J., Perez, E., \& Bowman, S. R. (2023). Language models don’t always say what they think: Unfaithful explanations in chain-of-thought prompting. \textit{Advances in Neural Information Processing Systems, 36}, 74952–74965. \url{https://doi.org/10.52202/075280-3275}

\refentry \hypertarget{ref258}{}Vaswani, A., Shazeer, N., Parmar, N., Uszkoreit, J., Jones, L., Gomez, A. N., Kaiser, Ł., \& Polosukhin, I. (2017). Attention is all you need. \textit{Advances in Neural Information Processing Systems, 30}, 5998–6008. \url{https://arxiv.org/abs/1706.03762}

\refentry \hypertarget{ref259}{}Wang, M., Ngo, S., Putluri, R., Hanebutt, R. A., Amouei, S., Wolfe, R., Davis, K., \& Hiniker, A. (2025). \textit{Botsplaining human vulnerability: An in-depth case study of youth self disclosure with ChatGPT} [Manuscript submitted for publication]. \url{https://marxvwang.com/assets/pdf/botsplaining_2025.pdf}

\refentry \hypertarget{ref260}{}Wei, J., Wang, X., Schuurmans, D., Bosma, M., Ichter, B., Xia, F., Chi, E., Le, Q. V., \& Zhou, D. (2022). Chain-of-thought prompting elicits reasoning in large language models. \textit{Advances in Neural Information Processing Systems, 35}, 24824–24837. \url{https://doi.org/10.52202/068431-1800}

\refentry \hypertarget{ref261}{}Weilnhammer, V., Hou, K. Y. C., Luettgau, L., Summerfield, C., Dolan, R., \& Nour, M. M. (2026). A clinically validated framework for auditing AI chatbot behavior in mental health interactions. \textit{Nature Medicine, 32}(10), 3730–3740. \url{https://doi.org/10.1038/s41591-026-04577-2}

\refentry \hypertarget{ref262}{}Weinstein, N., Itzchakov, G., \& Maniaci, M. R. (2025). Exploring the connecting potential of AI: Integrating human interpersonal listening and parasocial support into human-computer interactions. \textit{Computers in Human Behavior: Artificial Humans, 4}, Article 100149. \url{https://doi.org/10.1016/j.chbah.2025.100149}

\refentry \hypertarget{ref263}{}Weizenbaum, J. (1966). ELIZA – A computer program for the study of natural language communication between man and machine. \textit{Communications of the ACM, 9}(1), 36–45. \url{https://doi.org/10.1145/365153.365168}

\refentry \hypertarget{ref264}{}Williams, M., Carroll, M., Narang, A., Weisser, C., Murphy, B., \& Dragan, A. (2025). \textit{On targeted manipulation and deception when optimizing LLMs for user feedback}. International Conference on Learning Representations. \url{https://proceedings.iclr.cc/paper_files/paper/2025/hash/deed907f507e526a8dd20896d2bd7c49-Abstract-Conference.html}

\refentry \hypertarget{ref265}{}Wilner, S., Woolridge, D., \& Glick, M. (2021). Narrative embedding: Re-contextualization through attention. In \textit{Proceedings of the 2021 Conference on Empirical Methods in Natural Language Processing} (pp. 1393–1405). Association for Computational Linguistics. \url{https://doi.org/10.18653/v1/2021.emnlp-main.105}

\refentry \hypertarget{ref266}{}Wu, X., Wang, H., Yan, Z., Tang, X., Xu, P., Siok, W.-T., Li, P., Gao, J.-H., Lyu, B., \& Qin, L. (2026). Decoding and controlling emotion in LLMs through human-aligned representational geometry with enhanced interpretability. \textit{Computers in Human Behavior, 183,} Article 109051. \url{https://doi.org/10.1016/j.chb.2026.109051}

\refentry \hypertarget{ref267}{}Xing, J., Niu, T., \& Srivastava, S. (2025). Chameleon LLMs: User personas influence chatbot personality shifts. In \textit{Proceedings of the 2025 Conference on Empirical Methods in Natural Language Processing} (pp. 17314–17332). Association for Computational Linguistics. \url{https://doi.org/10.18653/v1/2025.emnlp-main.875}

\refentry \hypertarget{ref268}{}Yin, Y., Jia, N., \& Wakslak, C. J. (2024). AI can help people feel heard, but an AI label diminishes this impact. \textit{Proceedings of the National Academy of Sciences, 121}(14), Article e2319112121. \url{https://doi.org/10.1073/pnas.2319112121}

\refentry \hypertarget{ref269}{}Yin, Z., Wang, H., Horio, K., Kawahara, D., \& Sekine, S. (2024). Should we respect LLMs? A cross-lingual study on the influence of prompt politeness on LLM performance. In \textit{Proceedings of the Second Workshop on Social Influence in Conversations (SICon 2024)} (pp. 9–35). Association for Computational Linguistics. \url{https://doi.org/10.18653/v1/2024.sicon-1.2}

\refentry \hypertarget{ref270}{}Zao-Sanders, M. (2026, June 1). How people are really using AI in 2026. \textit{Harvard Business Review}. \url{https://hbr.org/2026/06/how-people-are-really-using-ai-in-2026}

\refentry \hypertarget{ref271}{}Zhang, Y., Zhao, D., Hancock, J. T., Kraut, R., \& Yang, D. (2026). Interaction with AI companions and psychological well-being. \textit{Nature Human Behaviour, 10}(10), 1966–1980. \url{https://doi.org/10.1038/s41562-026-02516-2}

\refentry \hypertarget{ref272}{}Zheng, L., Chiang, W.-L., Sheng, Y., Zhuang, S., Wu, Z., Zhuang, Y., Lin, Z., Li, Z., Li, D., Xing, E. P., Zhang, H., Gonzalez, J. E., \& Stoica, I. (2023). Judging LLM-as-a-judge with MT-Bench and Chatbot Arena. \textit{Advances in Neural Information Processing Systems, 36}, 46595–46623. \url{https://doi.org/10.52202/075280-2020}

\refentry \hypertarget{ref273}{}Zhou, J., Corbett, F., Byun, J., Porat, T., \& van Zalk, N. (2026). A systematic review and meta-analysis of psychological and behavioural responses in human-agent vs. human-human interactions. \textit{Communications Psychology, 4}, Article 102. \url{https://doi.org/10.1038/s44271-026-00466-z}
\par
\endgroup
\end{document}